\documentclass[a4paper,10pt]{article}

\usepackage{geometry}

\usepackage[T1]{fontenc}
\usepackage[utf8]{inputenc}

\usepackage{amssymb, amsthm, amsmath}

\usepackage{authblk}
\usepackage[hidelinks]{hyperref} 
\usepackage{url}
\usepackage{color}
\usepackage{booktabs,tabularx,array}

\theoremstyle{plain}
\newtheorem{theorem}{Theorem}[section]
\newtheorem{lemma}[theorem]{Lemma}
\newtheorem{proposition}[theorem]{Proposition}
\newtheorem{corollary}[theorem]{Corollary}

\theoremstyle{definition}
\newtheorem{definition}[theorem]{Definition} 
\newtheorem{remark}[theorem]{Remark}

\newcommand{\wt}{{\rm wt}}
\newcommand{\dd}{{\rm d}}
\newcommand{\C}{\mathcal{C}}
\newcommand{\V}{\mathcal{V}}
\newcommand{\U}{\mathcal{U}}
\newcommand{\A}{\mathcal{A}}
\newcommand{\B}{\mathcal{B}}
\newcommand{\D}{\mathcal{D}}
\newcommand{\I}{\mathcal{I}}

\newcommand{\Q}{\mathcal{Q}}
\newcommand{\SSS}{\mathcal{S}}
\newcommand{\F}{\mathbb{F}}
\newcommand{\N}{\mathbb{N}}
\newcommand{\Z}{\mathbb{Z}}
\newcommand{\LL}{\mathcal{L}}

\newcommand{\ee}{\mathbf{e}}
\newcommand{\cc}{\mathbf{c}}

\newcommand{\xx}{\mathbf{x}}
\newcommand{\yy}{\mathbf{y}}
\newcommand{\aaa}{\mathbf{a}}

\newcommand{\oo}{\mathbf{0}}

\newcommand{\hh}{\mathbf{h}}
\newcommand{\ww}{\mathbf{w}}
\newcommand{\bbeta}{\boldsymbol\beta}

\newcommand{\supp}{\mathrm{Supp}}

\newcommand{\im}{\mathrm{Im}}

\title{Optimal asymmetric quantum MDS codes\\and maximum subfield distance codes}
\author{Umberto Mart{\'i}nez-Pe\~{n}as \thanks{umberto.martinez@uva.es}}
\affil{IMUVa-Mathematics Research Institute,\\University of Valladolid, Spain}

\date{}

\begin{document}

\maketitle

\begin{abstract}
In this work, we construct several families of maximum $ \lambda $-subfield distance (or M$\lambda$D) codes, for reals $ \lambda \geq 1 $. First we show that, for a field extension degree $ m $ and any positive dimension divisible by $ m $, linear M$m$D codes attain the largest $ \lambda $-subfield distance for all reals $ \lambda \geq 1 $ and are M$\lambda$D for $ 1 \leq \lambda \leq m $. We then characterize when generalized Reed--Solomon (GRS) codes are M$\lambda$D, providing families of linear M$\lambda$D and M$m$D GRS codes that cover a wide range of parameters. We show that ordered MDS codes, in particular additive multiplicity codes, are M$m$D for all attainable parameters. We next characterize when Gabidulin codes whose evaluation points need not all be linearly independent are M$\lambda$D, obtaining longer M$\lambda$D codes for all reals $ \lambda \geq 1 $ and dimensions $ k < m $, and for some $ \lambda \geq 1 $ for $ k > n-m $. We then turn to optimal asymmetric quantum codes, which are stabilizer codes that attain the largest possible $ \lambda $-distance for all reals $ \lambda \geq 1 $. For even redundancy, we show that they are quantum MDS codes. We then construct families of optimal asymmetric quantum MDS codes from linear GRS M$2$D codes and additive multiplicity M$2$D codes, which complement each other in terms of the parameter ranges covered. Apart from being quantum MDS codes, they can correct at least double the number of phase-shift errors without sacrificing the number of flip errors they can correct, compared to the Hamming-metric correction guarantee of other quantum MDS codes.

\end{abstract}

\begingroup
  \renewcommand{\baselinestretch}{0.75}\normalsize
  \tableofcontents
\endgroup

\section{Introduction} \label{sec_intro}

%
Classical error-correcting codes are usually studied with respect to the Hamming metric, in which all nonzero symbol errors are assigned the same weight. However, the nature of the channel may suggest distinguishing different types of nonzero errors. In many physical implementations of qubits, differences between dephasing and relaxation rates lead to a strong bias towards diagonal (phase-shift) errors \cite{ioffe}. Exploiting this bias may significantly reduce the redundancy required for quantum error correction. The traditional approach to asymmetric quantum error correction uses two nested classical codes to protect against qudit-flips and phase-shifts separately (the CSS construction \cite{shor,steane}); see \cite{asymcss} and the general background in \cite{ketkar,quantumgeometry}. More recent work on the XZZX surface code \cite{xzzx} and on concatenated bosonic cat qubits \cite{cat2025} demonstrates the benefits of exploiting and even engineering noise bias. Here we pursue an algebraic approach, aiming to enhance phase-shift error correction without sacrificing the guaranteed correction capability against arbitrary errors, with an emphasis on exact distance parameters rather than on a particular physical architecture.

Grassl, Horlemann and Weger \cite{grassl} introduced the $\lambda$-subfield metric on $\F_{q^m}^n$, assigning weight $1$ to the nonzero elements in $\F_q$ and weight $\lambda$ to the elements outside $\F_q$. The case $m=2$ is particularly interesting for quantum codes over $q$-dimensional systems: after a suitable identification of the errors on a single qudit with $\F_{q^2}$, phase-shifts correspond to $\F_q^*$ and non-diagonal errors to $\F_{q^2}\setminus\F_q$. If $ \lambda \geq 1 $, then the metric gives a higher probability to phase-shift errors, and consequently, codes with large $ \lambda $-distance can correct more phase-shift errors without sacrificing their non-diagonal error correction capability, compared to the quantum MDS Hamming-metric correction guarantee (see Remark \ref{remark_more_phase_shift_errors}). In the case of a memoryless channel with a higher probability of errors in $ \F_q^* $, it also yields a maximum likelihood metric, with $\lambda$ determined by the probabilities (see \cite[Prop. 4.1]{galindo} and the Appendix).

In \cite{grassl}, the authors obtained a Singleton bound for the $ \lambda $-subfield metric, defined maximum $ \lambda $-subfield distance (M$\lambda$D) codes and noticed that MRD codes are M$\lambda$D for lengths $ n \leq m $ (thus not significant for $ m=2 $). Further theoretical properties of the $ \lambda $-subfield metric were recently obtained in \cite{kosovac, galindo}, and some Hermitian dual-containing cyclic codes with good $ \lambda $-distance were obtained in \cite{galindo}, together with the corresponding asymmetric stabilizer quantum codes. Although some examples of M$\lambda$D codes beyond MRD codes were obtained in \cite[Ex. 29 \& 31]{kosovac}, general explicit constructions covering general parameters are still lacking.

Our first goal is to construct explicit M$\lambda$D codes for diverse (nontrivial) parameters. We extend the Singleton bound for the $ \lambda $-subfield metric from \cite[Cor. 21]{grassl} to nonlinear codes, we show that M$m$D codes attain the largest possible $ \lambda $-subfield distance for all $ \lambda \geq 1 $, that they are M$\lambda$D whenever $ 1 \leq \lambda \leq m $, and that no M$\lambda$D codes of size $ q^{mk} $ exist if $ \lambda > m $ and $ m \leq k < n $, where $ k $ is a positive integer.

We provide three constructions of M$\lambda$D codes from classical codes. First, we compute the exact $\lambda$-subfield distance of generalized Reed--Solomon (GRS) codes \cite{reed-solomon} with evaluation points in $\F_q$ and multipliers in $\F_{q^m}$. Appropriate multipliers and power evaluation points yield explicit M$m$D codes that retain the $ \F_{q^m} $-linearity and the GRS structure, for any length $ n \leq 1 + (q-1)/{\rm gcd}(m,q-1) $. Second, we lower bound the $ m $-subfield metric by the Niederreiter--Rosenbloom--Tsfasman (NRT) metric \cite{niederreiter,nrt}, showing that $ \F_q $-linear (projective) multiplicity codes \cite{nrt, multiplicity} are M$m$D codes for all $ \F_q $-dimensions divisible by $ m $, and for any length $ n \leq q+1 $. We also observe that $ n=q+1 $ is the largest length for $ \F_q $-linear M$2$D codes when $ m=2 $, for nontrivial dimensions. Third, we relax the $ \F_q $-linear independence condition on the evaluation points of Gabidulin codes \cite{gabidulin} and characterize when such codes are M$\lambda$D, obtaining explicit $ \F_{q^m} $-linear M$m$D codes of dimension $ k < m $ for lengths $ n = q^s-1 $, where $ s $ is a positive integer. 

Our second goal is to construct quantum codes that are MDS for the usual quantum Singleton bound and achieve the largest $ \lambda $-subfield distance, simultaneously, for all reals $ \lambda \geq 1 $. We call such codes optimal asymmetric quantum MDS codes. The quantum MDS property alone is not sensitive to bias in the noise, since the Hamming metric gives the same weight to phase-shift errors and non-diagonal errors, as explained above. We construct $ \F_{q^2} $-linear Hermitian dual-containing M$2$D GRS codes and $ \F_q $-linear symplectic self-orthogonal M$2$D weighted multiplicity codes. The two constructions complement each other in terms of the parameter ranges they cover. Both constructions are quantum MDS with parameters $ [[n,n-2h,h+1]]_q $ (for certain values of $ n $ and $ h $), and are optimal asymmetric quantum codes since their $ \lambda $-subfield distance attains the upper bound $ \min\{\lambda h+1,2h+1\} $, simultaneously for all reals $ \lambda \geq 1 $, a bound that we prove for stabilizer quantum codes of complex dimension a power of $ q $. Such codes can correct at least double the number of phase-shift errors without sacrificing their non-diagonal error correction capability, compared to the Hamming-metric correction guarantee of other quantum MDS codes (see Remark \ref{remark_more_phase_shift_errors}). Moreover, no CSS quantum code built from $ \F_q $-linear codes with the same length and dimension can attain the same $ \lambda $-subfield distance for any $ 1 < \lambda < 2h+1 $ (see Remark \ref{remark_CSS_asymmetric}).

The manuscript is organized as follows. Section \ref{sec_subfield_metric} extends the $ \lambda $-subfield Singleton bound to nonlinear codes and proves that M$m$D codes attain the largest possible $ \lambda $-subfield distance for all reals $ \lambda \geq 1 $. Sections \ref{sec_reed_solomon}, \ref{sec_multiplicity} and \ref{sec_relaxed_gabidulin} contain the M$\lambda$D code constructions based on GRS, multiplicity and relaxed Gabidulin codes as described above. Section \ref{sec_quantum} revisits the importance of the $ \lambda $-subfield distance for asymmetric quantum error correction, gives a quantum $ \lambda $-subfield distance Singleton bound and the constructions of optimal asymmetric quantum MDS codes described above. Section~\ref{sec_summary_param} summarizes the parameters of our constructions (Table \ref{tab_classical_parameters} for M$\lambda$D codes and Table \ref{tab_quantum_parameters} for quantum codes). The Appendix provides a discussion on the $ \lambda $-subfield metric and channels with asymmetric noise and partial erasures.

\textbf{Notation:} Denote $ \mathbb{N} = \{ 0,1,2, \ldots \} $ and $ \mathbb{Z}_+ = \{ 1,2,3, \ldots \} $. For $ m,n \in \mathbb{Z} $ we denote $ [m,n] = \{ m,m+1, \ldots, n \} $ (if $ m \leq n $) and $ [n] = [1,n] $ (if $ n \geq 1 $). We fix a prime power $ q $ and denote by $ \F_q $ the finite field with $ q $ elements. For $ m,n \in \Z_+ $, we denote by $ \F_q^{m \times n} $ the space of $ m \times n $ matrices over $ \F_q $, and we define $ \F_q^n = \F_q^{1 \times n} $. We denote by $ \F_q[X] $ and $ \F_q[X]_{< n} $, respectively, the $ \F_q $-algebra of polynomials over $ \F_q $ with variable $ X $ and its subspace given by polynomials of degree less than $ n $. We also denote by $ \langle \A \rangle_{\F_q} $ the $ \F_q $-linear span of a subset $ \A $ of a vector space. We denote the zero vector space by $ 0 $.

\section{The subfield metric and M$\lambda$D codes} \label{sec_subfield_metric}

From now on, fix an integer $ m \geq 2 $ and the extension $ \F_q \subseteq \F_{q^m} $. In this section, we revisit the $ \lambda $-subfield metric and maximum $ \lambda $-subfield distance (M$\lambda$D) codes. We also provide some new results, including the fact that M$m$D codes attain the largest $ \lambda $-subfield distance for all reals $ \lambda \geq 1 $. The subfield metric was introduced in \cite[Def. 1]{grassl}.

\begin{definition} [\textbf{Subfield metric} \cite{grassl}]
For a real number $ \lambda \geq 1/2 $ and $ x \in \F_{q^m} $, we define its $ \lambda $-subfield weight as
$$ \wt_\lambda (x) = \left\lbrace \begin{array}{ll}
0 & \textrm{ if } x=0, \\
1 & \textrm{ if } x \in \F_q^*, \\
\lambda & \textrm{ if } x \in \F_{q^m} \setminus \F_q.
\end{array} \right. $$ 
For $ \xx = (x_1,x_2, \ldots, x_n) \in \F_{q^m}^n $, we define its $ \lambda $-subfield weight as
$$ \wt_\lambda(\xx) = \sum_{i=1}^n \wt_\lambda(x_i). $$
For $ \xx, \yy \in \F_{q^m}^n $, we define their $ \lambda $-distance as 
$$ \dd_\lambda(\xx,\yy) = \wt_\lambda(\xx - \yy). $$
For a code $ \C \subseteq \F_{q^m}^n $ (i.e., a subset), we define its minimum $ \lambda $-subfield distance as $ \dd_\lambda(\C) = \min \{ \dd_\lambda(\cc,\cc^\prime) : \cc,\cc^\prime \in \C, \cc \neq \cc^\prime \} $ if $ |\C| \geq 2 $ (otherwise, we always define minimum distances as infinite). If $ \C $ is additive, then
$$ \dd_\lambda(\C) = \min \{ \wt_\lambda(\cc) : \cc \in \C \setminus 0 \}. $$ 
\end{definition}

The subfield distance defines a metric for any real number $ \lambda \geq 1/2 $, and coincides exactly with the Hamming metric, $ \dd_H $, for $ \lambda = 1 $. However, the cases $ 1/2 \leq \lambda < 1 $ are not very interesting, since then the subfield metric is just a rescaling of the Hamming metric in most cases, as we next show (see also \cite[Rem. 3.8]{galindo}). 

\begin{proposition}
Let $ \C \subseteq \F_{q^m}^n $ be $ \F_{q^m} $-linear and let $ 1/2 \leq \lambda \leq 1 $. Then 
$$ \lambda \dd_H(\C) \leq \dd_\lambda(\C) \leq \lambda \dd_H(\C) + (1-\lambda) \left\lfloor\frac{\dd_H(\C)}{N}\right\rfloor , \qquad \textrm{where} \qquad N = \frac{q^m-1}{q-1}. $$
In particular, if $ \dd_H(\C)<N $, then $ \dd_\lambda(\C) = \lambda \dd_H(\C) $.
\end{proposition}
\begin{proof}
The lower bound follows immediately from $ \wt_\lambda(\xx) \geq \lambda \wt_H(\xx) $, which holds for all $ \xx \in \F_{q^m}^n $. For the upper bound, choose $ \cc \in \C \setminus 0 $ with $ \wt_H(\cc) = \dd_H(\C) = d $. The multiplicative group $ \F_{q^m}^* $ is partitioned into $N$ cosets modulo $\F_q^*$. By the pigeonhole principle, there exists $ \beta \in \F_{q^m}^* $ such that
$$ \left| \left\{ i \in [n] : c_i \in \beta \F_q^* \right\} \right| \leq \left\lfloor \frac{d}{N} \right\rfloor. $$
Since $ \C $ is $ \F_{q^m} $-linear, we have $ \beta^{-1}\cc \in \C $. Furthermore, $ \wt_H(\beta^{-1}\cc) = d $ and at most $\lfloor d/N\rfloor$ of its nonzero coordinates belong to $ \F_q $. Since $ \lambda \leq 1$, it follows that
$$ \dd_\lambda(\C) \leq \wt_\lambda(\beta^{-1}\cc) \leq \lambda d + (1-\lambda)\left\lfloor\frac{d}{N}\right\rfloor. $$
\end{proof}

For this reason, we will only consider $ \lambda \geq 1 $ from now on. Notice also that the coordinates in $ \F_{q^m}\setminus \F_q $ are supposed to be ``heavier'' than those in $ \F_q^* $ (see Subsection \ref{subsec_quantum_background} and the Appendix), which is a more intuitive reason to consider only $ \lambda \geq 1 $. 

The following Singleton bound was given in \cite[Cor. 21]{grassl} for $ \F_{q^m} $-linear codes. We extend it to linear and nonlinear codes.

\begin{proposition} [\textbf{Singleton bound} \cite{grassl}] \label{prop_singleton}
Given a (linear or nonlinear) code $ \C \subseteq \F_{q^m}^n $ such that $ k = \log_{q^m}|\C| $ is a positive integer (i.e., $ |\C| = q^{mk} $), we have that
\begin{equation}
\dd_\lambda(\C) \leq \lambda (n - k) + 1.
\label{eq_singleton}
\end{equation}
\end{proposition}
\begin{proof}
Consider the projection map $ \pi : \F_{q^m}^n \longrightarrow \F_{q^m}^{k-1} \times (\F_{q^m} / \F_q) $ given by
$$ \pi(\xx) = (x_1,x_2, \ldots, x_{k-1}, x_k + \F_q), $$
for $ \xx \in \F_{q^m}^n $. Since 
$$ |\C| = q^{mk} > q^{m(k-1) + (m-1)} = |\F_{q^m}^{k-1} \times (\F_{q^m} / \F_q)|, $$
there exist distinct $ \cc,\cc^\prime \in \C $ such that $ \pi(\cc) = \pi(\cc^\prime) $. Thus
$$ \dd_\lambda(\C) \leq \dd_\lambda(\cc,\cc^\prime) \leq \lambda(n-k) + 1. $$
\end{proof}

This motivates the following definition, given in \cite[Sec. 5.3]{grassl}.

\begin{definition} [\textbf{Maximum subfield distance} \cite{grassl}] \label{def_MlambdaD_codes}
We say that a (linear or nonlinear) code $ \C \subseteq \F_{q^m}^n $ is a maximum $ \lambda $-subfield distance code or an M$\lambda$D code if $ \log_{q^m}|\C| $ is a positive integer and equality holds in (\ref{eq_singleton}).
\end{definition}

\begin{remark} 
If $ \C \subseteq \F_{q^m}^n $ is $ \F_q $-linear, then $ \log_{q^m}|\C| $ is a positive integer if and only if $ \dim_{\F_q}(\C) $ is positive and divisible by $ m $.
\end{remark}

We have the following monotonicity property, proven in \cite[Th. 16]{kosovac} for $ \F_{q^m} $-linear codes. Their proof also applies word by word to nonlinear codes.

\begin{lemma} [\textbf{Monotonicity} \cite{kosovac}] \label{lemma_monotonicity}
If $ 1 \leq \lambda_1 \leq \lambda_2 $ and a (linear or nonlinear) code in $ \F_{q^m}^n $ is M$\lambda_2$D, then it is also M$\lambda_1$D. In particular, if it is M$\lambda$D (for $ \lambda \geq 1 $), then it is MDS (for the classical Hamming metric).
\end{lemma}

In other words, all of the M$\lambda$D codes considered in this manuscript are also MDS.

In many cases, we will need the following notion of support spaces for the $ \lambda $-subfield metric (notice it is independent of $ \lambda $ and only depends on the extension $ \F_q \subseteq \F_{q^m} $).

\begin{definition} [\textbf{Support spaces}] \label{def_support_spaces}
Given disjoint sets $ \A,\B \subseteq [n] $, we define the support space
$$ \V_{\A,\B} = \left\lbrace \xx \in \F_{q^m}^n : \begin{array}{ll}
x_i \in \F_q, & \forall i \in \A, \\
x_i \in \F_{q^m}, & \forall i \in \B, \\
x_i = 0, & \forall i \in [n]\setminus (\A \cup \B)
\end{array} \right\rbrace \subseteq \F_{q^m}^n . $$
\end{definition}

Observe that $ \V_{\A,\B} \subseteq \F_{q^m}^n $ is a Cartesian product of $ \F_q $ in the positions $ i \in \A $, $ \F_{q^m} $ in the positions $ i \in \B $, and $ 0 $ in the remaining positions. In particular, $ \V_{\A,\B} \subseteq \F_{q^m}^n $ is an $ \F_q $-linear subspace of dimension
\begin{equation}
\dim_{\F_q}(\V_{\A,\B}) = |\A| + m |\B| .
\label{eq_V_A_B_dimension}
\end{equation}
Finally, we have the following optimality property of M$m$D codes. Essentially, it states that a linear M$m$D code attains the largest $ \lambda $-subfield distance among all (linear and nonlinear) codes, for all $ \lambda \geq 1 $.

\begin{proposition} [\textbf{M$m$D optimality}] \label{prop_MmD_optimality}
Let $ \C \subseteq \F_{q^m}^n $ be a (linear or nonlinear) code such that $ k = \log_{q^m}|\C| $ is a positive integer (i.e., $ |\C| = q^{mk} $). For any real $ \lambda \geq m $, we have
\begin{equation}
\dd_\lambda(\C) \leq m(n-k) + 1 + (\lambda-m) \cdot \max \left\lbrace 0, h - \left\lfloor \frac{k-1}{m-1} \right\rfloor \right\rbrace ,
\label{eq_max_lambda_distance_for_m}
\end{equation}
where $ h = n-k $. In particular, we deduce the following:
\begin{enumerate}
\item
If $ m \leq k < n $, there is no M$\lambda$D code of size $ q^{mk} $ for $ \lambda > m $.
\item
If $ k \geq m $, an M$m$D code of size $ q^{mk} $ attains the bound (\ref{eq_max_lambda_distance_for_m}) for all $ \lambda \geq m $, and is M$\lambda$D for all reals $ \lambda $ with $ 1 \leq \lambda \leq m $.
\item
If $ k < m $, an M$m$D code of size $ q^{mk} $ is M$\lambda$D for all reals $ \lambda \geq 1 $.
\end{enumerate}
\end{proposition}
\begin{proof}
Define 
$$ b_0 = \max \left\lbrace 0, h - \left\lfloor \frac{k-1}{m-1} \right\rfloor \right\rbrace. $$
We have $ 0 \leq b_0 \leq h $. Put $ a_0 = mh + 1 - mb_0 \geq 1 $. Using the definition of $ b_0 $, it is easy to see that $ a_0 + b_0 \leq n $. Choose disjoint sets $ \A, \B \subseteq [n] $ with $ |\A| = a_0 $ and $ |\B| = b_0 $. Since $ \dim_{\F_q}(\V_{\A,\B}) = a_0 + mb_0 = mh + 1 $, we deduce that
$$ |\F_{q^m}^n / \V_{\A,\B}| = q^{mn - mh - 1} = q^{mk-1} < |\C|. $$
That is, the natural projection map $ \C \longrightarrow \F_{q^m}^n / \V_{\A,\B} $ is not injective. Therefore, there exist distinct $ \cc,\cc^\prime \in \C $ such that $ \cc - \cc^\prime \in \V_{\A,\B} $. By the definition of $ \V_{\A,\B} $, we have that
$$ \dd_\lambda(\C) \leq \dd_\lambda(\cc,\cc^\prime) \leq a_0 + \lambda b_0 = mh+1 + (\lambda -m) b_0, $$
which proves (\ref{eq_max_lambda_distance_for_m}).

Next, if $ \lambda > m $ and $ m \leq k < n $, then $ (k-1)/(m-1) \geq 1 $ and
$$ mh + 1 + (\lambda - m ) b_0 < \lambda h + 1, $$
thus there is no M$\lambda$D code of size $ q^{mk} $ for $ \lambda > m $ and $ m \leq k < n $. That is, Item 1 is proven.

Next assume that $ \C $ is an M$m$D code of size $ q^{mk} $, i.e., $ \dd_m(\C) = m h + 1 $, where $ h = n-k $. Let $ \lambda > m $ and choose distinct $ \cc,\cc^\prime \in \C $ such that $ \cc-\cc^\prime $ has $ a $ coordinates in $ \F_q^* $, $ b $ coordinates in $ \F_{q^m} \setminus \F_q $ and $ n-a-b $ zero coordinates. We have $ a+mb \geq mh + 1 $ and $ a+b \leq n $, therefore $ (m-1)b \geq mh + 1 - n $, which implies $ b \geq b_0 $. We thus conclude that
$$ \dd_\lambda(\cc,\cc^\prime) = a + \lambda b = a + mb + (\lambda - m) b \geq m h + 1 + (\lambda - m)b_0. $$ 
Thus $ \dd_\lambda(\C) $ attains (\ref{eq_max_lambda_distance_for_m}). In particular, Item 2 is proven for $ k \geq m $ (the M$\lambda$D property for $ 1 \leq \lambda \leq m $ is Lemma \ref{lemma_monotonicity}). Now if $ k < m $, it is easy to see that $ b_0 = h $. Therefore, since equality holds in (\ref{eq_max_lambda_distance_for_m}) for $ \lambda > m $, we have that
$$ \dd_\lambda(\C) = mh + 1 + (\lambda - m) b_0 = mh + 1 + (\lambda - m) h = \lambda h + 1, $$
and $ \C $ is M$\lambda$D for all $ \lambda > m $ and Item 3 is proven for $ k < m $ (again, $ \C $ is M$\lambda$D for $ 1 \leq \lambda \leq m $ by Lemma \ref{lemma_monotonicity}).
\end{proof}

Therefore, whenever possible, we will construct M$m$D codes rather than M$\lambda$D codes for other values of $ \lambda $. For quantum codes, the most interesting codes are thus M$2$D codes (see Section \ref{sec_quantum}).

\begin{remark} [\textbf{Simple M$m$D codes}] \label{remark_simple_MmD_codes}
There exist two easy ways to obtain M$m$D codes, but they yield very restricted parameters. First, as pointed out in \cite[Cor. 27]{grassl}, a maximum rank distance (MRD) code in $ \F_{q^m}^n $ of size $ q^{mk} $, for $ k $ a positive integer, is M$m$D if $ n \leq m $. For $ k < m $, we will construct much longer $ \F_{q^m} $-linear M$m$D codes of dimension $ k $ (over $ \F_{q^m} $) in Section \ref{sec_relaxed_gabidulin}. 

Another approach is to consider the Hamming weight $ \wt_H $ and distance $ \dd_H $ over the alphabet $ \F_q $ in $ \F_q^{mn} $. Let $ \gamma_1,\gamma_2, \ldots, \gamma_m \in \F_{q^m} $ be a basis of $ \F_{q^m} $ over $ \F_q $, such that $ \gamma_1 = 1 $. Define the $ \F_q $-linear vector space isomorphism $ \phi : \F_q^m \longrightarrow \F_{q^m} $ by
$$ \phi(\xx) = \sum_{j=1}^m x_j \gamma_j, $$
for $ \xx \in \F_q^m $, and extend it componentwise to an $ \F_q $-linear vector space isomorphism $ \phi : (\F_q^m)^n \longrightarrow \F_{q^m}^n $. Using that $ \gamma_1 = 1 $, it is easy to see that for $ \xx \in (\F_q^m)^n $,
$$ \wt_H(\xx) \leq \wt_m(\phi(\xx)). $$
Thus if $ \D \subseteq \F_q^{mn} $ is an MDS code of size $ q^{mk} $, then $ \C = \phi(\D) \subseteq \F_{q^m}^n $ is M$m$D, since $ \dd_H(\D) \leq \dd_m(\C) $ and the Singleton bounds for the Hamming metric in $ \F_q^{mn} $ and for the $m$-subfield metric in $ \F_{q^m}^n $ are both equal to $ m(n-k)+1 $. However, this approach has three significant limitations:
\begin{enumerate}
\item
The known MDS codes in $ \F_q^{mn} $ satisfy $ mn \leq q+1 $, that is, $ n \leq (q+1)/m $, which is conjectured to be maximum for linear codes of nontrivial dimension \cite[Conj. 1.4]{ball}, except when $ q $ is even and $ mk \in \{ 3, q-1 \} $. In Sections \ref{sec_reed_solomon}, \ref{sec_multiplicity} and \ref{sec_relaxed_gabidulin} we obtain M$m$D codes of lengths $ n = q, q+1, q^s-1 $, respectively, for a positive integer $ s $.
\item
If $ \D \subseteq \F_q^{mn} $ is $ \F_q $-linear, then $ \C = \phi(\D) \subseteq \F_{q^m}^n $ is only guaranteed to be $ \F_q $-linear, whereas the M$m$D codes in Sections \ref{sec_reed_solomon} and \ref{sec_relaxed_gabidulin} are $ \F_{q^m} $-linear.
\item
In order to obtain optimal asymmetric quantum MDS codes as in Section \ref{sec_quantum}, we also need to satisfy certain duality constraints not guaranteed by the MDS construction above.
\end{enumerate}
\end{remark}

\section{M$\lambda$D generalized Reed--Solomon codes} \label{sec_reed_solomon}

In this section, we compute the minimum $ \lambda $-subfield distance of generalized Reed--Solomon codes \cite{reed-solomon} with evaluation points in the subfield. We then characterize when they are M$\lambda$D in terms of some of their subfield subcodes. Finally, we give explicit M$\lambda$D generalized Reed--Solomon codes for any dimension and length $ n \leq q $ if $ 1 \leq \lambda \leq 1 + (m-1)/h $, and for any dimension and length $ n \leq 1 + (q-1)/{\rm gcd}(m,q-1) $ for $ \lambda = m $ (i.e., M$m$D generalized Reed--Solomon codes).

In this section, fix $ \beta_1, \beta_2, \ldots, \beta_n \in \F_{q^m}^* $ and distinct $ a_1,a_2, \ldots, a_n \in \F_q $ (thus $ n \leq q $). For $ t \in [n] $, define the (rectangular) generalized Vandermonde matrix
$$ H_t = \left( \begin{array}{cccc}
\beta_1 & \beta_2 & \ldots & \beta_n \\
a_1 \beta_1 & a_2 \beta_2 & \ldots & a_n \beta_n \\
\vdots & \vdots & \ddots & \vdots \\
a_1^{t-1} \beta_1 & a_2^{t-1} \beta_2 & \ldots & a_n^{t-1} \beta_n \\
\end{array} \right) \in \F_{q^m}^{t \times n}. $$

We start with the following characterization. In particular, we are computing exactly the minimum $ \lambda $-subfield distance of generalized Reed--Solomon codes, which we think is of interest independently of whether they are M$\lambda$D or not. 

\begin{theorem}[\textbf{Generalized Reed--Solomon codes}] \label{th_GRS}
Let $ k \in [n-1] $ and $ m \geq 2 $, and set $ h = n-k $. For $ t \in [h] $, define the $ \F_q $-linear codes
$$ \C_t = \{ \xx \in \F_q^n : H_t \xx^\intercal = \oo \} \subseteq \F_q^n \qquad \textrm{and} \qquad \delta_t = \dd_H(\C_t), $$
where $ \delta_t = \infty $ if $ \C_t = 0 $. Then for the ($ \F_{q^m} $-linear) generalized Reed--Solomon code
\begin{equation}
\C_{RS,h}(\aaa,\bbeta) = \{ \cc \in \F_{q^m}^n : H_h \cc^\intercal = \oo \} \subseteq \F_{q^m}^n ,
\label{eq_def_GRS_code}
\end{equation}
we have, for any real $ \lambda \geq 1 $, that
$$ \dd_\lambda(\C_{RS,h}(\aaa,\bbeta)) = \min \left( \{ \lambda h + 1 \} \cup \left\lbrace \delta_t + \lambda(h-t) : t \in [h], \delta_t \leq k+t \right\rbrace \right) . $$
In particular, since it is a $ k $-dimensional $ \F_{q^m} $-linear code, $ \C_{RS,h}(\aaa,\bbeta) $ is M$ \lambda $D if and only if
$$ \delta_t > \min \{ \lceil \lambda t \rceil , k+t \}, \qquad \textrm{for all } t \in [h]. $$
\end{theorem}
\begin{proof}
Let $ \cc \in \C_{RS,h}(\aaa,\bbeta) $ be nonzero, and define
$$ \A = \{ i \in [n] : c_i \in \F_q^* \} \qquad \textrm{and} \qquad \B = \{ i \in [n] : c_i \in \F_{q^m} \setminus \F_q \} . $$
Set $ a = |\A| $ and $ b = |\B| $. Notice that, since $ \C_{RS,h}(\aaa,\bbeta) $ is MDS of dimension $ k = n-h $, then $ a+b \geq h+1 $. If $ b \geq h $, then we have $ b \geq h+1 $ or $ a \geq 1 $, and in both cases,
$$ \wt_\lambda(\cc) = \lambda b + a \geq \lambda h + 1, $$
since $ \lambda \geq 1 $. Assume now that $ b < h $ and set $ t = h - b $. Define
$$ g_\B(X) = \prod_{j \in \B} (X - a_j) \in \F_q[X], $$
where $ g_\B(X) = 1 $ if $ \B = \varnothing $. For $ r \in [0,t-1] $, since $ \cc \in \C_{RS,h}(\aaa,\bbeta) $ and $ \deg(X^r g_\B(X) ) = r + b \leq t-1 + b = h-1 $, then
\begin{equation}
\sum_{i=1}^n c_i \beta_i a_i^r g_\B(a_i) = 0.
\label{eq_g_B_GRS_proof}
\end{equation}
Define now $ \xx \in \F_{q^m}^n $ by $ x_i = c_i g_\B(a_i) $, for $ i \in [n] $. Then $ \supp(\xx) = \A $ and therefore $ \xx \in \F_q^n $ (since $ c_i \in \F_q $ for $ i \in \A $). By (\ref{eq_g_B_GRS_proof}), we have that $ H_t \xx^\intercal = \oo $, that is, $ \xx \in \C_t $. Now since $ b < h $ and $ a+b \geq h+1 $, then $ a > 0 $. Thus $ \xx \neq \oo $ and
$$ a = \wt_H(\xx) \geq \dd_H(\C_t) = \delta_t . $$ 
Finally, since $ a \leq n-b = n - h + t = k + t $, we have $ \delta_t \leq a \leq k + t $ and 
$$ \wt_\lambda(\cc) = a + \lambda b = a + \lambda (h-t) \geq \delta_t + \lambda (h-t). $$
Thus we have proven the lower bound
$$ \dd_\lambda(\C_{RS,h}(\aaa,\bbeta)) \geq \min \left( \{ \lambda h + 1 \} \cup \left\lbrace \delta_t + \lambda(h-t) : t \in [h], \delta_t \leq k+t \right\rbrace \right) . $$
We next show the reversed inequality, i.e., the upper bound. Since $ \C_{RS,h}(\aaa,\bbeta) \subseteq \F_{q^m}^n $ has dimension $ k = n-h $, by the Singleton bound (Proposition \ref{prop_singleton}), we have
$$ \dd_\lambda(\C_{RS,h}(\aaa,\bbeta)) \leq \lambda h + 1. $$
Fix now $ t \in [h] $ such that $ \delta_t \leq k+t $. Set $ b = h-t $. Choose now a nonzero $ \xx \in \C_t $ with $ \wt_H(\xx) = \dd_H(\C_t) = \delta_t $ and define $ \A = \supp(\xx) $. Thus
$$ |\A| = \delta_t \leq k+t = n-b. $$
We may therefore choose $ \B \subseteq [n] \setminus \A $ with $ |\B| = b $. Once again consider $ g_\B(X) = \prod_{j \in \B} (X - a_j) \in \F_q[X] $. Define the $ \F_{q^m} $-linear map $ \varphi_\B : \C_{RS,h}(\aaa,\bbeta) \longrightarrow \F_{q^m}^n $ given by
$$ \varphi_\B(\cc) = (c_1 g_\B(a_1), c_2 g_\B(a_2) , \ldots, c_n g_\B(a_n)), $$
for $ \cc \in \C_{RS,h}(\aaa,\bbeta) $. If we define the $ \F_{q^m} $-linear code
$$ \C_{\B,t} = \{ \yy \in \F_{q^m}^n : H_t \yy^\intercal = \oo \textrm{ and } y_j = 0, \forall j \in \B \} \subseteq \F_{q^m}^n , $$
then we claim that $ \varphi_\B(\C_{RS,h}(\aaa,\bbeta)) = \C_{\B,t} $. The inclusion $ \varphi_\B(\C_{RS,h}(\aaa,\bbeta)) \subseteq \C_{\B,t} $ is trivial using again that $ \deg(X^r g_\B(X) ) = r + b \leq t-1 + b = h-1 $, for $ r \in [0,t-1] $. Now $ \varphi_\B $ is injective since every vector in $ \ker(\varphi_\B) $ is a codeword of $ \C_{RS,h}(\aaa,\bbeta) $ supported in $ \B $, but $ |\B| = b = h - t < h + 1 = \dd_H(\C_{RS,h}(\aaa,\bbeta)) $. Now by the invertibility of square Vandermonde matrices, we have that
$$ \dim_{\F_{q^m}}(\C_{\B,t}) = n - b - t = n - h = \dim_{\F_{q^m}}(\C_{RS,h}(\aaa,\bbeta)) = \dim_{\F_{q^m}}(\varphi_\B(\C_{RS,h}(\aaa,\bbeta))). $$
Thus $ \varphi_\B(\C_{RS,h}(\aaa,\bbeta)) = \C_{\B,t} $ and $ \varphi_\B $ is a vector space isomorphism between them. Now since $ \xx \in \C_{\B,t} $, there exists $ \cc \in \C_{RS,h}(\aaa,\bbeta) $ such that $ \varphi_\B(\cc) = \xx $. In particular, $ \cc \neq \oo $ (since $ \xx \neq \oo $) and
$$ c_i = \frac{x_i}{g_\B(a_i)} \in \F_q, $$
for all $ i \in [n] \setminus \B $. Thus
$$ \dd_\lambda(\C_{RS,h}(\aaa,\bbeta)) \leq \wt_\lambda(\cc) \leq \wt_H(\xx) + \lambda b = \delta_t + \lambda(h-t), $$
and we have proven the upper bound
$$ \dd_\lambda(\C_{RS,h}(\aaa,\bbeta)) \leq \min \left( \{ \lambda h + 1 \} \cup \left\lbrace \delta_t + \lambda(h-t) : t \in [h], \delta_t \leq k+t \right\rbrace \right) . $$
\end{proof}

We now use Theorem \ref{th_GRS} to construct explicit M$\lambda$D generalized Reed--Solomon codes, with parameters as explained at the beginning of this section (see also Table \ref{tab_classical_parameters}).

For the remainder of the section, we fix a basis $ \gamma_0, \gamma_1, \ldots, \gamma_{m-1} \in \F_{q^m} $ of $ \F_{q^m} $ over $ \F_q $. We start with a simple construction.

\begin{corollary} [\textbf{Simple multipliers}] \label{cor_GRS_simple}
Choose distinct $ a_1, a_2, \ldots, a_n \in \F_q $ and define
$$ \beta_i = \sum_{j=0}^{m-1} \gamma_j a_i^j \in \F_{q^m}^* , $$
for $ i \in [n] $. For $ k \in [n-1] $ and $ h = n-k $, the $ \F_{q^m} $-linear code $ \C_{RS,h}(\aaa,\bbeta) \subseteq \F_{q^m}^n $ from (\ref{eq_def_GRS_code}) is $ k $-dimensional (over $ \F_{q^m} $) and 
$$ \dd_\lambda(\C_{RS,h}(\aaa,\bbeta)) = \left\lbrace \begin{array}{ll}
\lambda h + 1 & \textrm{ if } k < m, \\
\min \{ \lambda h + 1, m+h \} & \textrm{ if } k \geq m.
\end{array} \right. $$
In particular, $ \C_{RS,h}(\aaa,\bbeta) $ is M$\lambda $D for every $ \lambda \geq 1 $ if $ k < m $, and otherwise for every $ \lambda $ such that
$$ 1 \leq \lambda \leq 1 + \frac{m-1}{h}. $$
\end{corollary}
\begin{proof}
In this case, expanding the entries of $ H_t $ over $ \F_q $ using the basis $ \gamma_0, \gamma_1, \ldots, \gamma_{m-1} $ gives a Vandermonde matrix whose rows are
$$ (a_1^{r+j}, a_2^{r+j}, \ldots, a_n^{r+j}) \in \F_q^n, $$
for $ r \in [0,t-1] $ and $ j \in [0,m-1] $. Thus $ r+j $ ranges from $ 0 $ until $ m+t-2 $. Therefore $ \delta_t = \infty $ if $ m+t-1 \geq n $ and $ \delta_t = m+t $ otherwise. In particular, $ \delta_t \leq k+t $ if and only if $ m \leq k $. The formula for $ \dd_\lambda(\C_{RS,h}(\aaa,\bbeta)) $ now follows from Theorem \ref{th_GRS}.
\end{proof}

In particular, for $ m = 2 $, we obtain M$\lambda$D generalized Reed--Solomon codes for any $ n \leq q $, any dimension $ k \in [n-1] $ and any real $ \lambda $ with 
$$ 1 \leq \lambda \leq \frac{h+1}{h}. $$

The next construction covers all dimensions and lengths $ n \leq q $ if $ m = 2 $ and $ q $ is even.

\begin{corollary} [\textbf{Power evaluation points}] \label{cor_GRS_powers}
Let $ x_1,x_2, \ldots, x_n \in \F_q $ be such that $ x_1^m, x_2^m , \ldots, x_n^m $ are distinct. Define
$$ a_i = x_i^m \in \F_q \qquad \textrm{and} \qquad \beta_i = \sum_{j=0}^{m-1} \gamma_j x_i^j \in \F_{q^m}^* , $$
for $ i \in [n] $. For $ k \in [n-1] $ and $ h = n-k $, the $ \F_{q^m} $-linear code $ \C_{RS,h}(\aaa,\bbeta) \subseteq \F_{q^m}^n $ from (\ref{eq_def_GRS_code}) is $ k $-dimensional (over $ \F_{q^m} $) and M$m$D.
\end{corollary} 
\begin{proof}
In this case, expanding the entries of $ H_t $ over $ \F_q $ using the basis $ \gamma_0, \gamma_1, \ldots, \gamma_{m-1} $ gives a Vandermonde matrix whose rows are
$$ (x_1^{mr+j}, x_2^{mr+j}, \ldots, x_n^{mr+j}) \in \F_q^n, $$
for $ r \in [0,t-1] $ and $ j \in [0,m-1] $. Thus $ mr+j $ ranges from $ 0 $ until $ mt-1 $. Therefore $ \delta_t = \infty $ if $ mt \geq n $ and $ \delta_t = mt + 1 $ if $ mt < n $. Thus the result follows from Theorem \ref{th_GRS}.
\end{proof}

In particular, we may obtain M$m$D generalized Reed--Solomon codes for any dimension $ k \in [n-1] $ and any length $ n $ with
$$ n \leq 1 + \frac{q-1}{{\rm gcd}(m,q-1)}. $$
If $ m = 2 $ and $ q $ is even, then we may obtain M$2$D codes of any dimension and any length $ n \leq q $. Furthermore, such codes are simply generalized Reed--Solomon codes.

\section{Additive M$m$D codes from multiplicity codes} \label{sec_multiplicity}

In this section, we show that the Niederreiter-Rosenbloom-Tsfasman (NRT) metric \cite{niederreiter, nrt} lower bounds the $ m $-subfield metric. Since multiplicity codes \cite{multiplicity, nrt} attain the Singleton bound for the NRT metric (i.e., they are ordered MDS), they will provide a family of $ \F_q $-linear M$m$D codes for any positive $ \F_q $-dimension divisible by $ m $ and any length $ n \leq q+1 $, for any $ q $. 

\begin{definition} [\textbf{NRT metric} \cite{niederreiter, nrt}] \label{def_NRT_metric} 
Given $ \xx = (x_1,x_2, \ldots, x_m) \in \F_q^m $, define its NRT weight as $ \wt_{NRT}(\oo) = 0 $ and if $ \xx \neq \oo $,
$$ \wt_{NRT}(\xx) = \max \{ j \in [m] : x_j \neq 0 \}. $$
Now, given $ \xx = (\xx_1,\xx_2, \ldots, \xx_n) \in (\F_q^m)^n $, we define its (multiblock) NRT weight as
$$ \wt_{NRT}(\xx) = \sum_{i=1}^n \wt_{NRT}(\xx_i). $$
For $ \xx,\yy \in (\F_q^m)^n $, we define their NRT distance as
$$ \dd_{NRT}(\xx,\yy) = \wt_{NRT}(\xx - \yy). $$ 
For a code $ \C \subseteq (\F_q^m)^n $, we define its minimum NRT distance as $ \dd_{NRT}(\C) = \min \{ \dd_{NRT}(\cc,\cc^\prime) : \cc,\cc^\prime \in \C, \cc \neq \cc^\prime \} $. If $ \C $ is additive, then
$$ \dd_{NRT}(\C) = \min \{ \wt_{NRT}(\cc) : \cc \in \C \setminus 0 \}. $$ 
\end{definition}

The NRT metric satisfies the following Singleton bound, given in \cite[Th. 1]{nrt}.

\begin{proposition} [\textbf{NRT Singleton bound} \cite{nrt}] \label{prop_singleton_nrt}
For a (linear or nonlinear) code $ \C \subseteq (\F_q^m)^n $ with $ k = \log_q | \C | $, we have that
\begin{equation}
\dd_{NRT}(\C) \leq mn - k + 1.
\label{eq_singleton_nrt}
\end{equation} 
We say that $ \C $ is ordered MDS if it attains (\ref{eq_singleton_nrt}).
\end{proposition}

Now we compare both the $ m $-subfield and NRT metrics. To this end, we fix throughout this section a basis $ \gamma_1,\gamma_2, \ldots, \gamma_m \in \F_{q^m} $ of $ \F_{q^m} $ over $ \F_q $, such that $ \gamma_1 = 1 $. Then we define the $ \F_q $-linear vector space isomorphism $ \phi : \F_q^m \longrightarrow \F_{q^m} $ given by
$$ \phi(\xx) = \sum_{j=1}^m x_j \gamma_j, $$
for $ \xx \in \F_q^m $, and we extend it componentwise to an $ \F_q $-linear vector space isomorphism $ \phi : (\F_q^m)^n \longrightarrow \F_{q^m}^n $. We have the following crucial result.

\begin{proposition} \label{prop_NRT_vs_subfield}
For $ \xx \in (\F_q^m)^n $, with notation as above, we have
$$ \wt_{NRT}(\xx) \leq \wt_m ( \phi(\xx) ). $$
In particular, if a (linear or nonlinear) code $ \C \subseteq (\F_q^m)^n $ is ordered MDS and $ k = \log_q|\C| $ is a positive integer divisible by $ m $, then $ \phi(\C) \subseteq \F_{q^m}^n $ is M$m$D.
\end{proposition}
\begin{proof}
Let $ \xx = (\xx_1,\xx_2, \ldots, \xx_n) \in (\F_q^m)^n $. For $ i \in [n] $, since $ \gamma_1 = 1 $, we have that $ \phi(\xx_i) \in \F_q^* $ if and only if $ \wt_{NRT}(\xx_i) = 1 $, and in all cases, $ \wt_{NRT}(\xx_i) \leq m $. Thus we immediately obtain $ \wt_{NRT}(\xx) \leq \wt_m ( \phi(\xx) ) $. 

Now assume that $ k = \log_q|\C| $ is a positive integer divisible by $ m $ and $ \C $ is ordered MDS (see Proposition \ref{prop_singleton_nrt}). Then by Proposition \ref{prop_singleton}, 
$$ mn - k + 1 = \dd_{NRT}(\C) \leq \dd_m(\phi(\C)) \leq m \left( n - \frac{k}{m} \right) + 1. $$
Hence all the inequalities are equalities and $ \phi(\C) $ is M$m$D.
\end{proof}

\begin{remark} [\textbf{Maximum M$2$D length}] \label{remark_NRT_2_subfield}
In fact, for $ \lambda = m = 2 $, we have that 
$$ \wt_{NRT}(\xx) = \wt_2 ( \phi(\xx) ), $$
for all $ \xx \in (\F_q^2)^n $. In particular, for a (linear or nonlinear) code $ \C \subseteq (\F_q^2)^n $, we have that 
$$ \dd_{NRT}(\C) = \dd_2(\phi(\C)). $$
Therefore, an $ \F_q $-linear code $ \C \subseteq (\F_q^2)^n $ is ordered MDS with $ \F_q $-dimension divisible by $ 2 $ if and only if $ \phi(\C) \subseteq \F_{q^2}^n $ is M$2$D. We deduce that if an $ \F_q $-linear M$2$D code exists in $ \F_{q^2}^n $, with even $ \F_q $-dimension $ k \in [2,2n-2] $, then 
\begin{equation}
n \leq q+1.
\end{equation}
This bound was proven for ordered MDS codes in \cite[Cor. 4.21]{Niederreiter1992} and \cite[Eq. (3.27)]{skriganov} for some dimensions, and was recently proven in \cite[Th. 7.2(17)]{OSR} for all $ \F_q $-dimensions in $ [2,2n-2] $ (and in fact for a more general metric).
\end{remark}

In order to define multiplicity codes, we need to revisit the concept of Hasse derivatives \cite{hasse}.

\begin{definition} [\textbf{Hasse derivatives} \cite{hasse}] \label{def_hasse_derivative}
Take $ f \in \F_q[X] $. Given a variable $ Y $, algebraically independent of $ X $, the polynomial $ f(X+Y) \in \F_q[X,Y] $ can be written uniquely as
$$ f(X+Y) = \sum_{i \in \N} f^{(i)}(X) Y^i, $$
for some polynomials $ f^{(i)}(X) \in \F_q[X] $, for $ i \in \N $. We define the $ i $th Hasse derivative of $ f(X) \in \F_q[X] $ as the polynomial $ f^{(i)}(X) \in \F_q[X] $, for $ i \in \N $.
\end{definition}

Notice that $ f^{(0)} = f $, and $ f^{(1)} = f^\prime $ is the usual derivative of $ f \in \F_q[X] $. The following relationship between Hasse derivatives and multiplicities of roots of polynomials is trivial and holds even though $ \F_q $ has positive characteristic (that is why Hasse derivatives are used).

\begin{proposition} \label{prop_multiplicity_hasse_derivatives}
Given $ f \in \F_q[X] $, $ a \in \F_q $ and a positive integer $ r $, we have that $ (X-a)^r $ divides $ f $ if and only if $ f^{(0)}(a) = f^{(1)}(a) = \ldots = f^{(r-1)}(a) = 0 $.
\end{proposition}

Multiplicity codes were introduced in \cite{nrt} (see also \cite[Def. 3.4]{multiplicity}). Notice however that we will use the reversed order for the Hasse derivatives. We will also consider the projective extension.

\begin{definition}[\textbf{Multiplicity codes} \cite{nrt}] \label{def_multiplicity_codes}
For $ f \in \F_q[X] $, we define its reversed $ m $th jet at $ a \in \F_q $ as
$$ J^{(m)}_a(f) = (f^{(m-1)}(a), f^{(m-2)}(a), \ldots, f^{(1)}(a), f(a)) \in \F_q^m. $$
Now fix $ k \in [mn] $, and for $ f(X) = f_0 + f_1 X + \cdots + f_{k-1}X^{k-1} \in \F_q[X] $, define the reversed $ m $th jet at infinity as
$$ J^{(m)}_\infty(f) = (f_{k-m}, f_{k-m+1}, \ldots, f_{k-2},f_{k-1}) \in \F_q^m, $$
where $ f_i = 0 $ if $ i < 0 $. Given distinct $ a_1, a_2, \ldots, a_n \in \F_q \cup \{ \infty \} $, we define the $ \F_q $-linear $ k $-dimensional multiplicity code on such points as
\begin{equation}
\C_{M,m,k}(\aaa) = \left\lbrace ( J^{(m)}_{a_1}(f), J^{(m)}_{a_2}(f), \ldots, J^{(m)}_{a_n}(f) ) : f \in \F_q[X]_{< k} \right\rbrace \subseteq (\F_q^m)^n.
\label{eq_def_multiplicity}
\end{equation}
\end{definition}

Using Proposition \ref{prop_multiplicity_hasse_derivatives}, it is easy to see that multiplicity codes are ordered MDS, a result that was stated in \cite[Sec. 3]{nrt} (including the point at infinity). However, the proof was left to the reader, thus we give a self-contained proof for convenience.

\begin{theorem} [\textbf{Multiplicity M$m$D codes}] \label{th_multiplicity_MmD}
For any $ n \leq q+1 $, any $ k \in [mn] $ and any distinct $ a_1,a_2, \ldots, a_n \in \F_q \cup \{ \infty \} $, the multiplicity code $ \C_{M,m,k}(\aaa) \subseteq (\F_q^m)^n $ is a $ k $-dimensional (over $ \F_q $) ordered MDS code. In particular,
\begin{enumerate}
\item
If $ m $ divides $ k $, then $ \phi(\C_{M,m,k}(\aaa)) \subseteq \F_{q^m}^n $ is an $ \F_q $-linear $ k $-dimensional M$m$D code.
\item
When $ m = 2 $, for any $ k \in [2n] $ (even or odd), we have $ \dd_2(\phi(\C_{M,m,k}(\aaa))) = 2n - k + 1 $.
\end{enumerate}
\end{theorem}
\begin{proof}
For a nonzero polynomial $ f(X) \in \F_q[X]_{<k} $, let $ \mu_a(f) $ denote the multiplicity of $ a $ as a root of $ f(X) $, for $ a \in \F_q $. In other words, $ \mu_a(f) $ is the largest $ r \in \N $ such that $ (X-a)^r $ divides $ f(X) $. We also set $ \mu_\infty(f) = k - 1 - \deg(f) $.

By Proposition \ref{prop_multiplicity_hasse_derivatives} and the definition of the reversed jet at infinity, we have that
$$ \wt_{\rm NRT} (J_a^{(m)}(f)) = m - \min\{m,\mu_a(f)\}, $$
for all $ a \in \F_q \cup \{ \infty \} $. Since the polynomials $ (X-a)^r $, for distinct $ a \in \F_q $, are pairwise coprime, we have that
$$ \sum_{i=1}^n \mu_{a_i}(f) \leq \sum_{a_i \neq \infty} \mu_{a_i}(f) + \mu_\infty(f) \leq \deg(f) + (k-1-\deg(f)) = k-1, $$
hence we deduce that
\begin{equation*}
\begin{split}
\sum_{i=1}^n\wt_{\rm NRT}(J_{a_i}^{(m)}(f)) & = mn - \sum_{i=1}^n \min \{ m, \mu_{a_i}(f) \} \\
 & \geq mn - \sum_{i=1}^n \mu_{a_i}(f) \\
 & \geq mn-k+1.
\end{split}
\end{equation*}
Therefore we deduce the injectivity of the encoding map in (\ref{eq_def_multiplicity}) and, by the Singleton bound (\ref{eq_singleton_nrt}), the ordered MDS property. Then Item 1 follows from Proposition \ref{prop_NRT_vs_subfield} and Item 2 follows from Remark \ref{remark_NRT_2_subfield}.
\end{proof}

Notice that such multiplicity M$m$D codes cover any possible $ \F_q $-dimension $ k $ divisible by $ m $, any field size $ q $ and any length $ n \leq q+1 $, where $ n = q+1 $ is the maximum length for $ \F_q $-linear M$2$D codes when $ m=2 $ for nontrivial dimensions (see Remark \ref{remark_NRT_2_subfield}). Hence they cover strictly more parameters than the M$m$D generalized Reed--Solomon codes from Section \ref{sec_reed_solomon}. However, multiplicity codes are generally only $ \F_q $-linear, whereas generalized Reed--Solomon codes are $ \F_{q^m} $-linear. Moreover, we will see in Section \ref{sec_quantum} that, when constructing quantum codes, both families complement each other in terms of the obtained quantum parameters.

\section{M$\lambda$D codes from linearized polynomials} \label{sec_relaxed_gabidulin}

In this section, we introduce a modification of Gabidulin codes \cite{gabidulin} where the evaluation points need not all be linearly independent, and characterize when such codes are M$\lambda$D codes. The dimensions (over $ \F_{q^m} $) of the constructions in this section are either low ($ k < m $) or high ($ k > n-m $), but they attain lengths $ n $ much larger than $ q $. This makes them an interesting alternative to the constructions seen so far.

\subsection{The general constructions} \label{subsec_relaxed_general}

A $q$-linearized polynomial over $ \F_{q^m} $ is a polynomial of the form
$$ f = f_0 X + f_1 X^q + f_2 X^{q^2} + \cdots + f_s X^{q^s} \in \F_{q^m}[X], $$
where $ f_0,f_1, \ldots, f_s \in \F_{q^m} $. We define its $ q $-degree as $ \deg_q(f) = s $ if $ f_s \neq 0 $, and we also set $ \deg_q(0) = - \infty $. For a positive integer $ k $, we denote by
$$ \LL_q \F_{q^m}[X] \qquad \textrm{and} \qquad \LL_q \F_{q^m}[X]_{<k} $$
the $ \F_{q^m} $-vector spaces of linearized polynomials and of linearized polynomials of $ q $-degree less than $ k $, respectively. Recall that, for $ f \in \LL_q \F_{q^m}[X] $, evaluating an element $ \beta \in \F_{q^m} $ in $ f $ constitutes an $ \F_q $-linear map. Moreover, its kernel has dimension at most $ \deg_q(f) $ if $ f \neq 0 $. See \cite[Ch. 3, Th. 3.50]{lidl}.

We need the concept of $ h $-wise independence.

\begin{definition}
Let $ h \in [n] $. We say that $ \beta_1, \beta_2 , \ldots, \beta_n \in \F_{q^m} $ are $ h $-wise independent if any $ h $ of them are $ \F_q $-linearly independent.
\end{definition}

We have the following characterization.

\begin{theorem} [\textbf{Relaxed Gabidulin codes}] \label{th_relaxed_gabidulin}
Let $ \beta_1, \beta_2, \ldots, \beta_n \in \F_{q^m} $ be arbitrary and write $ \bbeta = (\beta_1, \beta_2, \ldots, \beta_n) \in \F_{q^m}^n $. For $ k \in [n-1] $, define the $ \F_{q^m} $-linear code
$$ \C_{G,k}(\bbeta) = \{ (f(\beta_1), f(\beta_2), \ldots, f(\beta_n)) : f \in \LL_q \F_{q^m}[X]_{< k} \}. $$
The following properties are equivalent:
\begin{enumerate}
\item
$ \C_{G,k}(\bbeta) $ is $ k $-dimensional and M$ \lambda $D for some real $ \lambda > 1 $.
\item
$ \C_{G,k}(\bbeta) $ is $ k $-dimensional and M$ \lambda $D for every real $ \lambda \geq 1 $.
\item
$ \beta_1, \beta_2, \ldots, \beta_n $ are $ (k+1) $-wise independent.
\end{enumerate}
If these properties are satisfied, then $ k < m $. 
\end{theorem}
\begin{proof}
Clearly Item 2 implies Item 1. 

We now prove that Item 3 implies Item 2. Let $ \lambda \geq 1 $ be a real number and assume that $ \beta_1, \beta_2, \ldots, \beta_n $ are $ (k+1) $-wise independent. Let $ f \in \LL_q\F_{q^m}[X]_{< k} $ be nonzero and denote $ \cc = (f(\beta_1),f(\beta_2), \ldots, f(\beta_n)) \in \C_{G,k}(\bbeta) $. Let $ z $, $ a $ and $ b $ be the numbers of zero coordinates, coordinates in $ \F_q^* $ and coordinates in $ \F_{q^m} \setminus \F_q $, respectively, of $ \cc $. First, if $ z \geq k $, then we would have that $ \dim_{\F_q}(\ker(f)) \geq k $, since $ \beta_1, \beta_2, \ldots, \beta_n $ are $ k $-wise independent. However, this contradicts that
$$ \dim_{\F_q}(\ker(f)) \leq \deg_q(f) \leq k-1. $$
Hence $ z \leq k-1 $. Therefore $ \cc \neq \oo $ and $ \dim_{\F_{q^m}}(\C_{G,k}(\bbeta)) = k $.

Now, the $ \F_q $-linear map $ f : f^{-1}(\F_q) \longrightarrow \im(f) \cap \F_q $ is surjective with kernel $ \ker(f) $. Thus, again since $ \deg_q(f) \leq k-1 $, we have that
$$ \dim_{\F_q}(f^{-1}(\F_q)) = \dim_{\F_q} (\ker(f)) + \dim_{\F_q}(\im(f) \cap \F_q) \leq (k-1) + 1 = k. $$
Assume that $ z+a \geq k+1 $. We may assume that the first $ k + 1 $ coordinates of $ \cc $ lie in $ \F_q $. In that case, $ \beta_1, \beta_2, \ldots, \beta_{k+1} \in f^{-1}(\F_q) $ and are $ \F_q $-linearly independent. Hence we would deduce that $ \dim_{\F_q}(f^{-1}(\F_q)) \geq k+1 $, a contradiction. Therefore $ z+a \leq k $ and $ b \geq n-k $.

If $ b \geq n-k+1 $, then since $ \lambda \geq 1 $,
$$ \wt_\lambda(\cc) = a + \lambda b \geq \lambda (n-k+1) \geq \lambda (n-k) + 1. $$
If $ b = n-k $, then $ z+a = k $. Since $ z \leq k-1 $, then $ a \geq 1 $ and hence
$$ \wt_\lambda(\cc) = a + \lambda b = a + \lambda (n-k) \geq \lambda (n-k) + 1. $$ 
Thus Item 2 is proven.

We now prove that Item 1 implies Item 3. Let $ \lambda > 1 $ be a real such that $ \C_{G,k}(\bbeta) $ is M$ \lambda $D and $ \dim_{\F_{q^m}}(\C_{G,k}(\bbeta)) = k $. By Lemma \ref{lemma_monotonicity}, $ \C_{G,k}(\bbeta) $ is MDS of dimension $ k $, thus $ \beta_1, \beta_2, \ldots, \beta_n $ are $ k $-wise independent by \cite[Th. 2]{berger} or by \cite[Th. 3.10]{generalMSRD} (setting $ \ell=1 $).

Assume now that some $ k+1 $ evaluation points are $ \F_q $-linearly dependent. We may assume that $ \beta_1, \beta_2, \ldots, \beta_{k+1} $ are $ \F_q $-linearly dependent. Define
$$ \U = \langle \beta_1, \beta_2, \ldots, \beta_{k-1} \rangle_{\F_q} \qquad \textrm{and} \qquad \V = \langle \beta_1, \beta_2, \ldots, \beta_{k+1} \rangle_{\F_q}, $$
where $ \U = 0 $ if $ k = 1 $. Then $ \dim_{\F_q}(\V) = k $. By \cite[Ch.3, Th. 3.52]{lidl}, the polynomial
$$ f = \prod_{\beta \in \U} (X-\beta) \in \F_{q^m}[X] $$
is a linearized polynomial (i.e., it lies in $ \LL_q \F_{q^m}[X] $) of $ q $-degree $ \dim_{\F_q}(\U) = k-1 $. Since $ \ker(f) = \U $, then
$$ \dim_{\F_q}(f(\V)) = \dim_{\F_q}(\V) - \dim_{\F_q}(\U) = 1. $$
Thus there exists $ \beta \in \F_{q^m}^* $ such that $ g = \beta f \in \LL_q \F_{q^m}[X]_{< k} $ and $ g(\V) = \F_q $. 

In particular, $ \cc = (g(\beta_1),g(\beta_2) , \ldots, g(\beta_n)) \in \C_{G,k}(\bbeta) $, its first $ k-1 $ coordinates are zero and the next $ 2 $ coordinates lie in $ \F_q $. Hence
$$ \wt_\lambda(\cc) \leq 2 + \lambda (n-k-1) < \lambda (n-k) + 1, $$
and $ \C_{G,k}(\bbeta) $ is not M$\lambda$D, contradicting Item 1. Thus $ \beta_1, \beta_2, \ldots, \beta_n $ are $ (k+1) $-wise independent.
\end{proof}

\begin{remark}
In \cite[Th. 2]{berger} and \cite[Th. 3.10]{generalMSRD} (setting $ \ell=1 $), it was shown that $ \C_{G,k}(\bbeta) $ is MDS (i.e., M$1$D) of dimension $ k $ if and only if $ \beta_1, \beta_2, \ldots, \beta_n \in \F_{q^m} $ are $ k $-wise independent. Notice that the M$\lambda$D condition in Theorem \ref{th_relaxed_gabidulin} requires the evaluation points to be $ (k+1) $-wise independent. That is, the M$\lambda$D property requires $ k $-wise independence for $ \lambda = 1 $ and $ (k+1) $-wise independence for $ \lambda > 1 $.
\end{remark}

We now turn to the dual codes, which interestingly are not M$\lambda$D under the same conditions as in Theorem \ref{th_relaxed_gabidulin}. Thus their M$\lambda$D characterization requires a different theorem and proof. This is because, in general, the dual of an M$\lambda$D code is not M$\lambda$D.

\begin{theorem} [\textbf{Dual relaxed Gabidulin codes}] \label{th_relaxed_Moore}
Let $ h \in [n-1] $ and $ \beta_1, \beta_2, \ldots, \beta_n \in \F_{q^m} $, and assume some subset of $ h $ of them is $ \F_q $-linearly independent. Define the $ \F_{q^m} $-linear code
$$ \C_{M,h}(\bbeta) = \{ \cc \in \F_{q^m}^n : M_h(\bbeta) \cc^\intercal = \oo \} \subseteq \F_{q^m}^n, $$
where $ \bbeta = (\beta_1, \beta_2, \ldots, \beta_n) \in \F_{q^m}^n $ and
$$ M_h(\bbeta) = \left(
\begin{array}{cccc}
\beta_1 & \beta_2 & \cdots & \beta_n \\
\beta_1^q & \beta_2^q & \cdots & \beta_n^q \\
\vdots & \vdots & \ddots & \vdots \\
\beta_1^{q^{h-1}} & \beta_2^{q^{h-1}} & \cdots & \beta_n^{q^{h-1}}
\end{array}
\right) \in \F_{q^m}^{h \times n} $$
is the $ h $th Moore matrix on $ \bbeta $. Define also the auxiliary $ \F_q $-linear Hamming-metric code
$$ \C_H = \left\lbrace \cc \in \F_q^n : \sum_{i=1}^n c_i \beta_i = 0 \right\rbrace \subseteq \F_q^n . $$
Setting $ \delta = \dd_H(\C_H) $ (with $ \delta = \infty $ if $ \C_H = 0 $), we have that $ \dim_{\F_{q^m}}(\C_{M,h}(\bbeta)) = n-h $ and
$$ \dd_\lambda(\C_{M,h}(\bbeta)) = \min \{ \lambda h + 1, \delta \}, $$
for all $ \lambda \geq 1 $. In particular, $ \C_{M,h}(\bbeta) $ is M$\lambda$D if and only if $ \delta \geq \lambda h + 1 $.
\end{theorem}
\begin{proof}
The $ h \times h $ submatrix of $ M_h(\bbeta) $ on $ h $ $ \F_q $-linearly independent evaluation points is invertible by \cite[Ch. 3, Lemma 3.51]{lidl}. Thus $ M_h(\bbeta) $ has rank $ h $ and $ \dim_{\F_{q^m}}(\C_{M,h}(\bbeta)) = n-h $.

Now, for $ \xx = (x_1,x_2, \ldots, x_n) \in \F_q^n $, we have that
$$ \sum_{i=1}^n x_i \beta_i^{q^j} = \left( \sum_{i=1}^n x_i \beta_i \right)^{q^j}, $$
for all $ j \in \N $. Thus $ \C_{M,h}(\bbeta) \cap \F_q^n = \C_H $ (independently of $ h $) and
$$ \dd_\lambda(\C_{M,h}(\bbeta)) \leq \dd_\lambda(\C_H) = \dd_H(\C_H) = \delta. $$
Together with the Singleton bound (Proposition \ref{prop_singleton}), we obtain $ \dd_\lambda(\C_{M,h}) \leq \min \{ \lambda h + 1, \delta \} $.

Now suppose there exists a nonzero $ \cc \in \C_{M,h}(\bbeta) $ such that $ \wt_\lambda(\cc) < \min \{ \lambda h + 1, \delta \} $. Let 
$$ \A = \{ i \in [n] : c_i \in \F_q^* \} \qquad \textrm{and} \qquad \B = \{ i \in [n] : c_i \in \F_{q^m} \setminus \F_q \}. $$
If $ a = |\A| $ and $ b = |\B| $, then $ \wt_\lambda(\cc) = a+ \lambda b < \min \{ \lambda h + 1, \delta \} $. Since $ \lambda \geq 1 $, we have $ |\A \cup \B| = a+b < \delta $. In particular, $ \{ \beta_i : i \in \A \cup \B \} $ has size $ a+b $ and is $ \F_q $-linearly independent (since $ \delta = \dd_H(\C_H) $). We now distinguish two cases.

\textit{Case 1:} If $ a=0 $, then $ \lambda b < \lambda h + 1 $ implies $ b \leq h $ (since $ \lambda \geq 1 $). Now let $ M \in \F_{q^m}^{h \times b} $ be the submatrix of $ M_h(\bbeta) $ formed by its $ b $ columns indexed by $ \B $. Since $ \cc $ is zero outside of $ \B $, it gives a nontrivial $ \F_{q^m} $-linear combination of the columns of $ M $. Since $ \{ \beta_i : i \in \B \} $ is $ \F_q $-linearly independent of size $ b \leq h $, the columns of $ M $ are $ \F_{q^m} $-linearly independent by \cite[Ch. 3, Lemma 3.51]{lidl}. Thus we reach a contradiction.

\textit{Case 2:} If $ a > 0 $, then $ b \leq h-1 $, since otherwise $ a + \lambda b \geq \lambda h + 1 $. If we set 
$$ \gamma = \sum_{i \in \A} c_i \beta_i \in \F_{q^m}, $$
then $ \{ \gamma \} \cup \{ \beta_i : i \in \B \} $ is $ \F_q $-linearly independent of size $ b+1 $ since $ \{ \beta_i : i \in \A \cup \B \} $ is $ \F_q $-linearly independent of size $ a+b $. For $ j \in [0,h-1] $, we have
$$ 0 = \sum_{i \in \A} c_i \beta_i^{q^j} + \sum_{i \in \B} c_i \beta_i^{q^j} = \gamma^{q^j} + \sum_{i \in \B} c_i \beta_i^{q^j}. $$
This also gives a nontrivial $ \F_{q^m} $-linear combination of the $ b+1 \leq h $ columns of the $ h $th Moore matrix on $ \{ \gamma \} \cup \{ \beta_i : i \in \B \} $, which is a contradiction again since this latter set is $ \F_q $-linearly independent of size $ b+1 $.  
\end{proof}

\subsection{Long explicit code families} \label{subsec_long_explicit}

As usual in the $ t $-wise independent literature (see \cite{berger, gopalan-MR, generalMSRD}), we may construct $ t $-wise independent sets using Hamming-metric codes in a smaller field. This yields the following explicit M$\lambda$D code constructions, where we use the notation from Theorems \ref{th_relaxed_gabidulin} and \ref{th_relaxed_Moore}.

\begin{corollary}[\textbf{M$\lambda$D from Hamming metric}] \label{cor_kplus1_wise_indep}
Let $ k,h \in [n-1] $, $ r \in [\min\{m,n\}] $ and let $ \C_H \subseteq \F_q^n $ be an $ [n,n-r,\delta]_q $ $ \F_q $-linear Hamming-metric code (i.e., $ \delta = \dd_H(\C_H) $, where $ \delta = \infty $ if $ r=n $) with parity-check matrix $ H = (\hh_1, \hh_2, \ldots, \hh_n) $ $ \in \F_q^{r \times n} $. Let $ \varphi : \F_q^r \longrightarrow \F_{q^m} $ be an injective $ \F_q $-linear map and define $ \beta_i = \varphi(\hh_i) $ for $ i \in [n] $. 
\begin{enumerate}
\item
$ \dim_{\F_{q^m}}(\C_{G,k}(\bbeta)) = k $ and $ \C_{G,k}(\bbeta) $ is $M\lambda D$ for every real $ \lambda \geq 1 $ if and only if $ \delta \geq k+2 $.
\item
For a real $ \lambda \geq 1 $, $ \dim_{\F_{q^m}}(\C_{M,h}(\bbeta)) = n-h $ and $ \C_{M,h}(\bbeta) $ is $M\lambda D$ if and only if $ \delta \geq \lambda h + 1 $.
\end{enumerate}
\end{corollary}
\begin{proof}
Since $ H $ has rank $ r $, $ \varphi $ is injective and $ \F_q $-linear, and $ r \leq m $, we have
$$ \dim_{\F_q} (\langle\beta_1,\ldots,\beta_n\rangle_{\F_q}) = r . $$
Hence the Moore determinant on any $ \F_q $-linearly independent subset of $ \{ \beta_1, \beta_2, \ldots, \beta_n \} $ of size $ r $ is nonzero \cite[Ch. 3, Lemma 3.51]{lidl}. We deduce that $ \dim_{\F_{q^m}}(\C_{G,k}(\bbeta)) = k $ if $ \delta \geq k+2 $ and $ \dim_{\F_{q^m}}(\C_{M,h}(\bbeta)) = n-h $ if $ \delta \geq \lambda h + 1 $ (since $ \delta \leq r+1 $, in the case $ r < n $, by the Hamming-metric Singleton bound).

Now, given $ c_1,c_2, \ldots, c_n \in \F_q $, we have by $ \F_q $-linearity that 
\begin{equation}
\sum_{i=1}^n c_i \beta_i = \varphi\left(\sum_{i=1}^n c_i\mathbf{h}_i\right).
\label{eq_C_H}
\end{equation}
Hence, for $ t \in [n] $, $ \beta_1,\beta_2, \ldots, \beta_n $ are $ t $-wise independent if and only if $ \delta \geq t+1 $. Thus Item 1 follows from the characterization in Theorem \ref{th_relaxed_gabidulin}. We also see from (\ref{eq_C_H}) that $ \C_H $ is the Hamming-metric code from Theorem \ref{th_relaxed_Moore}, and Item 2 follows.
\end{proof}

Corollary \ref{cor_kplus1_wise_indep} provides a rich family of M$\lambda$D codes from classical Hamming-metric codes. In particular, any $ [n,n-r,\delta]_q $ Hamming-metric code, with $ 1 \leq r \leq \min\{m,n\} $, yields an $ [n,k,\lambda(n-k)+1]_{q^m} $ M$\lambda$D code for all
$$ m \geq r, \qquad 1 \leq k \leq \min \{ n-1, \delta -2 \} \qquad \textrm{and} \qquad \lambda \geq 1, $$
via the relaxed Gabidulin construction, and an $ [n, n-h, \lambda h + 1]_{q^m} $ M$\lambda$D code for all
$$ m \geq r, \qquad 1 \leq h \leq \min \left\lbrace n-1, \left\lfloor \frac{\delta -1}{\lambda} \right\rfloor \right\rbrace \qquad \textrm{and} \qquad \lambda \geq 1, $$
via the dual relaxed Gabidulin construction. The former has a low rate and a high distance, whereas the latter has a high rate and a low distance.

As an example, we show what parameters we obtain when using classical BCH codes. Let $ s $ be a positive integer, set $ n = q^s-1 $, and let $ \alpha \in \F_{q^s}^* $ be a primitive element. For an integer $ \Delta \in [2,n+1] $, let $ \C_H \subseteq \F_q^n $ be the BCH code whose generator polynomial is the least common multiple of the minimal polynomials over $ \F_q $ of
$$ 1,\alpha,\alpha^2,\ldots,\alpha^{\Delta-2} \in \F_{q^s}^* . $$
By the BCH bound \cite[Th. 4.5.3]{pless}, we have that $ \dd_H(\C_H) \geq \Delta $. Moreover, by
\cite[Th.~4.2.1]{pless}, the redundancy or codimension of $ \C_H $ is 
$$ r = n-\dim_{\F_q}(\C_H) = \left|\bigcup_{i=0}^{\Delta-2} \mathcal{C}_i \right|, $$
where $ \C_i = \{ i, iq, iq^2, \ldots \} $ modulo $ n $ denotes the $ q $-cyclotomic coset of $ i \in [0,n-1] $. Since $ |\C_0| = 1 $, $ |\C_i| \leq s $ and $ \C_{iq} = \C_i $, for $ i \in [0,n-1] $, we obtain
$$ r \leq 1 + s \left\lceil \frac{q-1}{q}(\Delta-2) \right\rceil. $$
Thus we obtain the following M$\lambda$D codes.

\begin{corollary} \label{cor_gabidulin_BCH}
With notation and assumptions as in Corollary \ref{cor_kplus1_wise_indep}, and being $ \C_H $ as above, the following hold:
\begin{enumerate}
\item
For every real $ \lambda \geq 1 $, every $ k \in [n-1] $ and every
$$ m\geq 1+s\left\lceil\frac{q-1}{q}k\right\rceil, $$ 
there is a $ k $-dimensional $ \F_{q^m} $-linear M$ \lambda $D code $ \C_{G,k}(\bbeta) \subseteq \F_{q^m}^n $, where $ n = q^s-1 $.
\item
For every real $ \lambda \geq 1 $, every $ h \in [n-1] $ with $ \lambda h \leq n $ and every
$$ m \geq \max \left\{ 2 , 1 + s \left\lceil \frac{q-1}{q}(\lceil\lambda h\rceil-1) \right \rceil \right\}, $$ 
there is an $ (n-h) $-dimensional $ \F_{q^m} $-linear M$ \lambda $D code $ \C_{M,h}(\bbeta) \subseteq \F_{q^m}^n $, where $ n = q^s-1 $.
\end{enumerate}
\end{corollary}
\begin{proof}
For the BCH code $ \C_H $, choose $ \Delta = k+2 $ in Item 1 and $ \Delta = \lceil\lambda h\rceil+1 $ in Item 2. The result follows from Corollary \ref{cor_kplus1_wise_indep}.
\end{proof}

\section{Optimal asymmetric quantum MDS codes} \label{sec_quantum}

In this section, we revisit stabilizer quantum codes, obtain a quantum subfield-distance Singleton bound (Theorem \ref{th_quantum_singleton_subfield}) and define optimal asymmetric quantum codes, which attain the largest $ \lambda $-subfield distance for all reals $ \lambda \geq 1 $ simultaneously, and are quantum MDS for even redundancy. We then provide such optimal codes from the generalized Reed--Solomon M$2$D codes and projective multiplicity M$2$D codes from Sections \ref{sec_reed_solomon} and \ref{sec_multiplicity}, respectively. As shown in Remark \ref{remark_more_phase_shift_errors}, they can correct at least double the number of phase-shift errors without sacrificing their flip error correction capability, compared to the Hamming-metric correction guarantee of other quantum MDS codes. See Table \ref{tab_quantum_parameters} for a summary of parameters. We set $ m=2 $ throughout this section.

\subsection{Stabilizer quantum codes} \label{subsec_quantum_background}

In this subsection, we briefly revisit stabilizer quantum error-correcting codes and the importance of the subfield metric. See \cite{ketkar, quantumgeometry} for further details on stabilizer quantum codes, and \cite[Sec. 3]{grassl} and \cite[Sec. 4]{galindo} for asymmetric quantum error correction in the subfield metric. Recall that the Calderbank--Shor--Steane (CSS) construction \cite{shor, steane} is included in the stabilizer construction by \cite[Lemma 20]{ketkar}.

The complex space $ (\mathbb{C}^q)^{\otimes n} \cong \mathbb{C}^{q^n} $ represents $ n $ qudits, each of dimension $ q $. In contrast with words over finite fields, we will represent complex vectors as column vectors. A quantum code is just a complex subspace $ \Q \subseteq \mathbb{C}^{q^n} $. The stored or sent information is a unit-length vector $ |\psi \rangle \in \Q $. If $ \dim(\Q) = q^{k_Q} $ (over $ \mathbb{C} $), then $ \Q $ encodes $ k_Q $ qudits into $ n $ qudits. 

The stabilizer technique \cite{ketkar} can be used to construct such a quantum code $ \Q $ from codes in $ \F_{q^2}^n $, as follows. Let $ |a\rangle \in \mathbb{C}^q $, for $ a \in \F_q $, represent the standard basis of $ \mathbb{C}^q $ (in some fixed order of $ \F_q $). Fix $ \omega = e^{(2 \pi i)/p} \in \mathbb{C} $, a primitive $ p $th complex root of $ 1 $ ($ p $ is the prime dividing $ q $). For $ x,y \in \F_q $, define the matrices $ X(y),Z(x) \in \mathbb{C}^{q \times q} $ by
$$ X(y) |a\rangle = |a+y\rangle \qquad \textrm{and} \qquad Z(x)|a\rangle = \omega^{{\rm tr}(xa)}|a\rangle, $$
for $ a \in \F_q $, where $ {\rm tr} : \F_q \longrightarrow \F_p $ is the trace of the extension $ \F_p \subseteq \F_q $.

Now, fix $ \gamma \in \F_{q^2} \setminus \F_q $ and consider the basis $ 1,\gamma $ of $ \F_{q^2} $ over $ \F_q $. We can write any $ \cc \in \F_{q^2}^n $ as $ \cc = \xx + \gamma \yy $, for unique $ \xx,\yy \in \F_q^n $. Define $ X(\yy) $ and $ Z(\xx) $ as the tensor products of $ X(y_i) $ and $ Z(x_i) $, respectively, for $ i \in [n] $. We also set
$$ E(\cc) = X(\yy)Z(\xx) \in \mathbb{C}^{q^n \times q^n}, $$
which is also the tensor product of $ X(y_i)Z(x_i) $, for $ i \in [n] $. Then $ E $ gives a bijection between $ \F_{q^2}^n $ and a basis of complex operators, which act on vectors of $ n $ qudits $ |\psi\rangle \in \mathbb{C}^{q^n} $.

Let $ \SSS \subseteq \F_{q^2}^n $ be an $ \F_q $-linear code such that $ \SSS \subseteq \SSS^{\perp_s} $, where the dual is taken with respect to the symplectic form
\begin{equation}
\langle \xx_1 + \gamma \yy_1 , \xx_2 + \gamma \yy_2 \rangle_s = \xx_1 \yy_2^\intercal - \xx_2 \yy_1^\intercal \in \F_q,
\label{eq_simplectic}
\end{equation}
for $ \xx_1,\xx_2,\yy_1,\yy_2 \in \F_q^n $. Then 
$$ E(\cc_1)E(\cc_2) = \omega^{{\rm tr}( \langle \cc_1, \cc_2 \rangle_s )} E(\cc_2)E(\cc_1) = E(\cc_2)E(\cc_1), $$
for $ \cc_1,\cc_2 \in \SSS $. Hence it can be shown that we may choose $ \alpha_\cc \in \mathbb{C}^* $ with $ |\alpha_\cc| = 1 $, for $ \cc \in \SSS $, such that $ \{ \alpha_\cc E(\cc) : \cc \in \SSS \} $ is a commutative group, called the stabilizer group of $ \SSS $. Thus the following quantum code is well defined:
$$ \Q = \{ |\psi\rangle \in \mathbb{C}^{q^n} : \alpha_\cc E(\cc) |\psi\rangle = |\psi\rangle, \forall \cc \in \SSS \} \subseteq \mathbb{C}^{q^n} . $$
In a way, the operators or matrices $ E(\cc) \in \mathbb{C}^{q^n \times q^n} $, for $ \cc \in \SSS $, restrict the vectors of $ \Q $ in a similar way as a classical parity-check matrix provides the restrictions for a word to be in a linear code. If $ \dim_{\F_q}(\SSS) = r $, then it can be shown that $ \dim_{\mathbb{C}}(\Q) = q^{n-r} $, i.e., $ k_Q = n-r $ (again, analogously to parity-check matrices and classical linear codes). 

Now define the $ \F_q $-linear code $ \C = \SSS^{\perp_s} \subseteq \F_{q^2}^n $. As shown above, given $ \cc \in \F_{q^2}^n $, we have $ \cc \in \C $ if and only if $ E(\cc)E(\cc^\prime) = E(\cc^\prime)E(\cc) $, for all $ \cc^\prime \in \SSS $ (using the $ \F_q $-linearity of $ \SSS $). That is, $ \C $ corresponds to the Pauli operators that commute with every stabilizer in $ \SSS $.

In this scenario, it is enough to correct errors that correspond with Pauli operators $ E(\ee) \in \mathbb{C}^{q^n \times q^n} $, for $ \ee \in \F_{q^2}^n $. A codeword $ |\psi\rangle \in \Q $ is sent and $ E(\ee)|\psi\rangle \in \mathbb{C}^{q^n} $ is received. Let $ \ee_1,\ee_2 \in \F_{q^2}^n $ be two possible errors. If $ \ee_1-\ee_2 \in \F_{q^2}^n \setminus \C $, then it can be shown that $ E(\ee_1)\Q $ and $ E(\ee_2)\Q $ are orthogonal, thus the actual error, say $ \ee_1 $, may be distinguished from the other ones and thus recovered. Since $ E(\ee_1) $ is invertible, we may recover the codeword $ |\psi\rangle \in \Q $. Now if $ \ee_1 - \ee_2 \in \SSS $, then by definition, $ E(\ee_1 - \ee_2) |\psi\rangle = \alpha_{\ee_1-\ee_2}^{-1} |\psi\rangle $, and it can be shown that it is enough to apply either $ E(\ee_1)^{-1} $ or $ E(\ee_2)^{-1} $ to the received word, indistinctively. Hence the problematic case is $ \ee_1 - \ee_2 \in \C \setminus \SSS $. If $ r < n $, define the minimum relative distance
$$ \dd_H(\Q) = \dd_H(\C,\SSS) = \min \{ \wt_H(\cc) : \cc \in \C \setminus \SSS \} \geq \dd_H(\C). $$
Then, for $ t \in \N $, we may jointly correct every pair of distinct errors $ \ee_1,\ee_2 \in \F_{q^2}^n $ such that $ \wt_H(\ee_1) \leq t $ and $ \wt_H(\ee_2) \leq t $, if and only if $ 2t < \dd_H(\Q) $, since in that case, $ \ee_1 - \ee_2 \notin \C \setminus \SSS $. In particular, if $ 2t < \dd_H(\C) $, then we may also distinguish $ \ee_1 $ from $ \ee_2 $.

In this scenario, if $ d = \dd_H(\Q) = \dd_H(\C,\SSS) $, then we say that $ \Q $ has parameters
$$ [[n, k_Q, d]]_q . $$

The importance of the subfield metric, as shown in \cite{grassl, galindo}, is that not all quantum errors occur with the same probability in a physical quantum system. Recall that an error corresponds to $ E(\ee) = X(\yy)Z(\xx) \in \mathbb{C}^{q^n \times q^n} $, where $ \ee = \xx + \gamma \yy \in \F_{q^2}^n $ and $ \xx,\yy \in \F_q^n $. At an individual qudit, for $ i \in [n] $, the error acts as
$$ X(y_i)Z(x_i) |a\rangle = \omega^{{\rm tr}(x_ia)}|a+y_i\rangle. $$
We say that $ x_i $ and $ y_i $ are the phase-shift and flip components of the error $ \ee $ at position $ i \in [n] $. Hence if $ e_i \in \F_q^* $, there is only a phase-shift error at position $ i $, and if $ e_i \in \F_{q^2} \setminus \F_q $, then there is a flip component (and possibly a phase-shift error). 

The Hamming metric assigns both phase-shift and flip errors the same weight. However, if $ \lambda \geq 1 $, then the $ \lambda $-subfield weight $ \wt_\lambda(\ee) $ (for $ m=2 $) gives a lower weight to phase-shift errors. This different weight reflects the fact that phase-shift errors are more likely than flip errors. See the Appendix for a more precise channel model. If we define 
$$ \dd_\lambda(\Q) = \dd_\lambda(\C,\SSS) = \min \{ \wt_\lambda(\cc) : \cc \in \C \setminus \SSS \} \geq \dd_\lambda(\C), $$
then $ \Q $ may correct all errors $ \ee \in \F_{q^2}^n $ with $ \wt_\lambda(\ee) \leq t $ if $ 2t < \dd_\lambda(\Q) $. In this case, it means that $ \ee $ contains $ a $ pure phase-shift errors and $ b $ errors with a flip component, satisfying $ a + \lambda b \leq t $. Intuitively, by giving a larger weight to $ b $, the quantum code may correct more phase-shift errors, which is important in physical implementations since the former are more common. Interestingly, as we will see in Remark \ref{remark_more_phase_shift_errors}, our quantum MDS code constructions do not sacrifice their correction capability of flip errors in spite of being able to correct at least double the number of phase-shift errors (compared to the Hamming-metric correction guarantee of other quantum MDS codes).

\subsection{Quantum optimality in the subfield metric} \label{subsec_quantum_optimality}

Let the notation and assumptions be as in Subsection \ref{subsec_quantum_background}. In this subsection, we establish a Singleton-like upper bound for $ \dd_\lambda(\Q) $ and a duality result for the $ 2 $-subfield metric (for $ m = 2 $). These results are new to the best of our knowledge and motivate the concept of optimal asymmetric quantum MDS codes.

Recall that $ \SSS \subseteq \F_{q^2}^n $ is $ \F_q $-linear such that $ \SSS \subseteq \SSS^{\perp_s} $, for the symplectic form (\ref{eq_simplectic}). Recall also that $ \dim_{\F_q}(\SSS) = r < n $ and $ \Q $ encodes $ k_Q = n-r $ qudits into $ n $ qudits. 

Only for the following Singleton bounds will we consider $ \SSS \subseteq \F_{q^2}^n $ to be $ \F_p $-linear (i.e., only additive). In this case, we set $ \dim_{\F_p}(\SSS) = sr $ if $ q=p^s $, for a positive integer $ s $. It is also required that $ \SSS \subseteq \SSS^{\perp_p} $, where the dual is taken with respect to the $ \F_p $-bilinear form
$$ \langle \xx, \yy \rangle_p = {\rm tr}(\langle \xx,\yy \rangle_s) \in \F_p, $$
for $ \xx,\yy \in \F_{q^2}^n $, where $ \langle \xx,\yy \rangle_s \in \F_q $ is the symplectic form from (\ref{eq_simplectic}), and $ {\rm tr} : \F_q \longrightarrow \F_p $ is the trace of the extension $ \F_p \subseteq \F_q $. If $ \SSS $ is $ \F_q $-linear, then $ \SSS^{\perp_p} = \SSS^{\perp_s} $ by \cite[Lemma 3.1]{klappenecker}.

The usual quantum Singleton bound was given in \cite[Th. 2]{rains} and \cite[Cor. 28]{ketkar}.

\begin{proposition} [\textbf{Quantum Singleton bound} \cite{rains, ketkar}] \label{prop_quantum_singleton}
Assume that $ \SSS \subseteq \F_{q^2}^n $ is $ \F_p $-linear, with $ \SSS \subseteq \C = \SSS^{\perp_p} \subseteq \F_{q^2}^n $ and $ \dim_{\F_p}(\SSS) = sr $ if $ q = p^s $, for a positive integer $ s $. Then $ k_Q \leq n - 2 \dd_H(\Q) + 2 $, that is,
\begin{equation}
2(\dd_H(\Q) - 1) \leq r.
\label{eq_quantum_singleton}
\end{equation}
We say that $ \Q $ is quantum MDS if equality holds in (\ref{eq_quantum_singleton}). In particular, in such a case $ r = n-k_Q $ must be even.
\end{proposition}

We now give a quantum Singleton bound for the $ \lambda $-subfield metric of stabilizer codes $ \Q $ of complex dimension a power of $ q $, which recovers (\ref{eq_quantum_singleton}) for $ \lambda = 1 $ (the Hamming-metric case).

\begin{theorem} [\textbf{Quantum subfield Singleton bound}] \label{th_quantum_singleton_subfield}
Assume that $ \SSS \subseteq \F_{q^2}^n $ is $ \F_p $-linear and $ \SSS \subseteq \C = \SSS^{\perp_p} \subseteq \F_{q^2}^n $. Let $ h\in \N $ and $ e \in \{ 0 ,1 \} $ be such that $ r = 2h + e < n $, where $ \dim_{\F_p}(\SSS) = sr $ if $ q = p^s $, for a positive integer $ s $. For any real $ \lambda \geq 1 $,
\begin{equation}
\dd_\lambda(\Q) \leq \left\lbrace \begin{array}{ll}
\min \{ \lambda h + 1, 2h + 1 \} & \textrm{ if } r = 2h, \\
\min \{ \lambda(h+1) , 2h+2 \} & \textrm{ if } r = 2h + 1.
\end{array} \right.
\label{eq_quantum_singleton_subfield}
\end{equation}
\end{theorem}
\begin{proof}
Let $ \LL = \F_q^n \subseteq \F_{q^2}^n $, which is also $ \F_p $-linear. Moreover, $ \LL^{\perp_p} = \LL $ and
\begin{equation*}
\begin{split}
\dim_{\F_p}(\C \cap \LL) & = \dim_{\F_p}((\SSS + \LL)^{\perp_p}) \\
 & =  2sn - \dim_{\F_p}(\SSS) - \dim_{\F_p}(\LL) + \dim_{\F_p}(\SSS \cap \LL) \\
 & = s(n-r) + \dim_{\F_p}(\SSS \cap \LL).
\end{split}
\end{equation*}
Choose an $ \F_p $-linear subspace $ \D \subseteq \C \cap \LL $ with $ \C \cap \LL = \D \oplus (\SSS \cap \LL) $. Since $ \D \setminus 0 \subseteq (\C \setminus \SSS) \cap \F_q^n $ and $ |\D| = q^{n-r} $, the classical Hamming-metric Singleton bound yields
$$ \dd_\lambda (\Q) \leq \dd_\lambda(\D) = \dd_H(\D) \leq r+1. $$
Now let $ \cc \in \C \setminus \SSS $ such that $ \dd_H(\Q) = \wt_H(\cc) $. Then by Proposition \ref{prop_quantum_singleton},
$$ \dd_\lambda(\Q) \leq \wt_\lambda(\cc) \leq \lambda \wt_H(\cc) = \lambda \dd_H(\Q) \leq \lambda (h+1). $$
This proves (\ref{eq_quantum_singleton_subfield}) for $ r = 2h+1 $. Assume now that $ r = 2h $. If $ \dd_H(\Q) \leq h $, then $ \dd_\lambda(\Q) \leq \lambda h $ and (\ref{eq_quantum_singleton_subfield}) is proven. Thus assume that $ \dd_H(\Q) \geq h + 1 $, which attains the quantum Singleton bound (\ref{eq_quantum_singleton}).  By the purity theorem for quantum MDS codes \cite[Th. 2]{rains} (see also \cite[Lemma 61]{ketkar}), the associated classical codes satisfy $ \dd_H(\C) = h+1 $ and $ \dd_H(\SSS) = n-h+1 $ (we implicitly assume $ r > 0 $, since if $ r=0 $, then $ \dd_\lambda(\Q) = 1 $ and the result follows in this case).

Choose disjoint sets $ \A, \B \subseteq [n] $ with $ |\A| = 1 $ and $ |\B| = h $. Since $ \V_{\A,\B} \subseteq \F_{q^2}^n $ is $ \F_q $-linear (Definition \ref{def_support_spaces}), $ \dim_{\F_p}(\V_{\A,\B}) = s(2h+1) $ by (\ref{eq_V_A_B_dimension}) and $ \dim_{\F_p}(\C) = 2sn - \dim_{\F_p}(\SSS) = s(2n-2h) $, we have
\begin{equation*}
\begin{split}
\dim_{\F_p}(\C \cap \V_{\A,\B}) & \geq \dim_{\F_p}(\C) + \dim_{\F_p}(\V_{\A,\B}) - 2 sn \\
 & = s(2n - 2h) + s(2h+1) - 2sn = s > 0.
\end{split}
\end{equation*}
Furthermore, since every $ \xx \in \V_{\A,\B} $ satisfies $ \wt_H(\xx) \leq h+1 $ and $ \dd_H(\SSS) = n-h+1 > h+1 $ (since $ 2h = r < n $), we deduce also that $ \SSS \cap \V_{\A,\B} = 0 $. Hence there exists $ \cc \in (\C \setminus \SSS) \cap \V_{\A,\B} $. Thus we conclude that
$$ \dd_\lambda(\Q) \leq \wt_\lambda(\cc) \leq |\A| + \lambda |\B| = \lambda h + 1, $$
and (\ref{eq_quantum_singleton_subfield}) is proven in all cases.
\end{proof}

\begin{remark}
Combining \cite[Prop. 4.3(a) \& Rem. 4.7(1)]{galindo}, one may obtain the bound $ \dd_\lambda(\Q) \leq r+1 $ for Hermitian constructions and CSS quantum codes. The bound (\ref{eq_quantum_singleton_subfield}) is generally tighter (since $ r+1 $ is the second component of the minimum) and applies to any stabilizer quantum code of dimension $ q^{k_Q} $, for a positive integer $ k_Q $. 
\end{remark}

The quantum subfield Singleton bound motivates the following definition.

\begin{definition} [\textbf{Optimal asymmetric quantum codes}] \label{def_quantum_MlambdaD}
We say that a stabilizer code $ \Q \subseteq \mathbb{C}^{q^n} $ (from the classical codes $ \SSS \subseteq \F_{q^2}^n $ and $ \C = \SSS^{\perp_p} $ as above, i.e., $ \SSS \subseteq \C $) is an optimal asymmetric quantum code if equality holds in the bound (\ref{eq_quantum_singleton_subfield}) for all reals $ \lambda \geq 1 $.
\end{definition}

\begin{remark} [\textbf{Quantum MDS codes}]
Notice that, if $ r = 2h $ is even and $ \Q $ is an optimal asymmetric quantum code, then $ \Q $ is quantum MDS, since (\ref{eq_quantum_singleton_subfield}) coincides with (\ref{eq_quantum_singleton}) for $ \lambda = 1 $ and even $ r $.
\end{remark}

\begin{remark} [\textbf{Correcting more phase-shift errors}] \label{remark_more_phase_shift_errors}
Observe that any quantum MDS code has $ \dd_H(\Q) = h+1 $, hence it can correct any error $ \ee \in \F_{q^2}^n $ with $ a $ components in $ \F_q^* $ (phase-shift errors) and $ b $ components in $ \F_{q^2} \setminus \F_q $ (flip errors with possibly phase-shift errors), such that $ 2 \wt_H(\ee) \leq h $, i.e.,
$$ 2(a+b) \leq h . $$
However, if $ \Q $ is an optimal asymmetric quantum MDS code, then it can correct any error $ \ee \in \F_{q^2}^n $ such that $ 2 \wt_2(\ee) \leq 2h $, i.e.,
$$ a+2b \leq h. $$
Therefore, compared to the Hamming-metric correction guarantee of quantum MDS codes, we see that $ \Q $ can correct at least double the number of phase-shift errors without sacrificing its flip error correction capability. More precisely, the number of correctable phase-shift errors goes from $ \lfloor h/2 \rfloor $ to $ h $, while the number of correctable flip errors remains $ \lfloor h/2 \rfloor $.
\end{remark}

\begin{remark} [\textbf{Asymmetric CSS codes}] \label{remark_CSS_asymmetric}
The original CSS quantum code construction \cite{shor, steane} already allows for asymmetric quantum error correction of phase-shift and flip errors. However, optimal asymmetric quantum MDS codes as in Definition \ref{def_quantum_MlambdaD} outperform any CSS code constructed from $ \F_q $-linear nested codes in the subfield metric for many reals $ \lambda \geq 1 $. 

Indeed, let $ \Q_{\rm CSS} $ be a CSS code constructed from $ \F_q $-linear codes, with the same length $ n $ and quantum dimension $ k_Q = n-2h $, where $ h \geq 1 $. By the asymmetric quantum Singleton bound \cite[Lemma 3.3]{asymcss}, its asymmetric distances $ d_Z $ and $ d_X $ satisfy
$$ d_Z+d_X \leq 2h+2. $$
Moreover, by \cite[Prop. 4.3(b)]{galindo}, we have that
$$ \dd_\lambda(\Q_{\rm CSS}) = \min\{d_Z,\lambda d_X\}. $$
Combining both, we obtain
$$ \dd_\lambda(\Q_{\rm CSS}) \leq \frac{\lambda}{\lambda+1}(d_Z+d_X) \leq \frac{\lambda(2h+2)}{\lambda+1}. $$
It is straightforward to check that, if $ 1 < \lambda < 2h+1 $, then
$$ \frac{\lambda(2h+2)}{\lambda+1} < \min\{\lambda h+1,2h+1\} = \dd_\lambda(\Q), $$
where $\Q$ is any optimal asymmetric quantum MDS code with the same length and quantum dimension.

Therefore, our optimal asymmetric quantum MDS codes have strictly larger minimum $\lambda$-subfield distances than all CSS codes constructed from $ \F_q $-linear codes with the same length and quantum dimension, whether pure or impure, for every real $ 1 < \lambda < 2h+1 $. 
\end{remark}

For the quantum code construction in the following subsections, we need the following duality theorem for M$2$D codes (notice this is not true for the general $ \lambda $-subfield metric for any $ m \geq 2 $ by the constructions in Section \ref{sec_relaxed_gabidulin}). By Remark \ref{remark_NRT_2_subfield}, the following lemma can also be deduced from the duality of ordered MDS codes (see \cite[Cor. 3.5]{martin} and \cite[Th. 4.1(i)]{skriganov}). Since using such results requires a translation to the language in this paper, we give a self-contained proof.

\begin{lemma} [\textbf{M$2$D duality}] \label{lemma_M2D_duality}
Let $ \D \subseteq \F_{q^2}^n $ be an $ \F_q $-linear code with $ \dim_{\F_q}(\D) = \ell $ and $ 1 \leq \ell < 2n $, then
$$ \dd_2(\D) = 2n - \ell + 1 \qquad \Longleftrightarrow \qquad \dd_2(\D^{\perp_s}) = \ell + 1. $$
In particular, if $ \ell $ is even, then $ \D $ is M$2$D if and only if so is $ \D^{\perp_s} $. 
\end{lemma}
\begin{proof}
Let $ \A,\B \subseteq [n] $ be disjoint and set $ \I=[n]\setminus(\A\cup\B)$. Then using the symplectic form (\ref{eq_simplectic}) and the facts that $ \V_{\A,\B} $ is a Cartesian product of copies of $ 0 $, $ \F_q $ and $ \F_{q^2} $, and that $ (\F_q^n)^{\perp_s} = \F_q^n $ in $ \F_{q^2}^n $, it is easy to see that
$$ \V_{\A,\B}^{{\perp_s}} = \V_{\A,\I}. $$
Assume $ \dd_2(\D) = 2n-\ell+1 $. By (\ref{eq_V_A_B_dimension}), if $ \dim_{\F_q}(\V_{\A,\B}) = |\A| + 2 |\B| = \ell $, then $ \dim_{\F_q}(\V_{\A,\I}) = |\A| + 2 |\I| = 2n - \ell $, and since any codeword $ \cc \in \V_{\A,\I} $ has $ \wt_2(\cc) \leq |\A| + 2 |\I| = 2n - \ell $, then $ \D \cap \V_{\A,\I} = 0 $. Thus $ \D + \V_{\A,\I} = \F_{q^2}^n $, and therefore $ \D^{\perp_s} \cap \V_{\A,\B} = 0 $. We deduce that $ \dd_2(\D^{{\perp_s}}) \geq \ell+1 $. Now if $ \dim_{\F_q}(\V_{\A,\B}) = \ell + 1 $, since $ \dim_{\F_q}(\D) = \ell $, then
\begin{equation*}
\begin{split}
\dim_{\F_q}(\D^{\perp_s} \cap \V_{\A,\B}) & = \dim_{\F_q}(\D^{\perp_s}) + \dim_{\F_q}(\V_{\A,\B}) - \dim_{\F_q}(\D^{\perp_s} + \V_{\A,\B}) \\
 & \geq (2n - \ell) + (\ell + 1) - 2n \geq 1.
\end{split}
\end{equation*}
Thus there exists a nonzero $ \cc \in \D^{\perp_s} \cap \V_{\A,\B} $, and we conclude that 
$$ \dd_2(\D^{\perp_s}) \leq \wt_2(\cc) \leq |\A| + 2|\B| = \ell + 1, $$
and we are done. The reversed implication follows by duality.
\end{proof}

Hence we deduce the following.

\begin{corollary} [\textbf{M$2$D optimality}] \label{cor_M2D_optimality_quantum}
Let $ \SSS \subseteq \F_{q^2}^n $ be $ \F_q $-linear, $ \dim_{\F_q}(\SSS) = r \in [n-1] $, define $ \C = \SSS^{\perp_s} \subseteq \F_{q^2}^n $ and assume that $ \SSS \subseteq \C $. Then
$$ \dd_2(\SSS) = 2n - r + 1 \qquad \Longleftrightarrow \qquad \dd_2(\C) = r+1, $$
and in such a case, $ \Q $ is an optimal asymmetric quantum code. In particular, if $ r = 2h $, with $ h \in \N $, then $ \Q $ is an optimal asymmetric quantum MDS code with parameters
$$ [[n,n-2h,h+1]]_q \qquad \textrm{and} \qquad \dd_\lambda(\Q) = \min \{ \lambda h +1, 2h + 1 \}, \qquad \forall \lambda \geq 1. $$
\end{corollary}
\begin{proof}
The $ 2 $-distance equivalence is Lemma \ref{lemma_M2D_duality}. Assume that $ \dd_2(\C) = r+1 $. Let $ r = 2h + e $, with $ h \in \N $ and $ e \in \{0,1\} $. For any nonzero $ \cc \in \C $,
$$ r+1 = \dd_2(\C) \leq \wt_2(\cc) \leq 2 \wt_H(\cc). $$
Hence
$$ \dd_H(\C) \geq \left\lceil \frac{r+1}{2} \right\rceil = \left\lceil \frac{2h + e + 1}{2} \right\rceil = h+1. $$
Now, given a nonzero $ \cc \in \C $ with $ a $ components in $ \F_q^* $ and $ b $ components in $ \F_{q^2} \setminus \F_q $, we have $ \wt_H(\cc) = a+b $ and $ \wt_\lambda(\cc) = a + \lambda b $, for $ \lambda \geq 1 $. Thus if $ 1 \leq \lambda \leq 2 $, then
\begin{equation*}
\begin{split}
\wt_\lambda(\cc) = a + \lambda b & = (2-\lambda ) (a+b) + (\lambda -1) (a+2b) \\
 & = (2 - \lambda) \wt_H(\cc) + (\lambda - 1) \wt_2(\cc) \\
 & \geq (2-\lambda ) \dd_H(\C) + (\lambda -1) \dd_2(\C) \\
 & \geq (2 - \lambda) (h+1) + (\lambda - 1) (r+1) \\
 & = 1 - e + \lambda (h+e).
\end{split}
\end{equation*}
Therefore equality holds in (\ref{eq_quantum_singleton_subfield}) whenever $ 1 \leq \lambda \leq 2 $. If $ \lambda \geq 2 $, then $ \dd_\lambda(\C) \geq \dd_2(\C) = r+1 = 2h+e+1 $, and equality holds in (\ref{eq_quantum_singleton_subfield}) also in this case.
\end{proof}

\subsection{Constructions from generalized Reed--Solomon codes} \label{subsec_quantum_GRS}

We will now construct optimal asymmetric quantum MDS codes as in Corollary \ref{cor_M2D_optimality_quantum} using the generalized Reed--Solomon codes with power evaluation maps as in Corollary \ref{cor_GRS_powers}. We will give two separate constructions, one for $ q $ even and one for $ q $ odd. 

In this subsection, fix $ m = 2 $. If $ q $ is even, choose any positive integer $ n \leq q $, and if $ q $ is odd, choose $ n \geq 3 $ that divides $ (q-1)/2 $. If $ q $ is even, fix any $ \gamma \in \F_{q^2} \setminus \F_q $. If $ q $ is odd, let $ \alpha $ be a primitive element of $ \F_{q^2} $ and let $ \gamma = \alpha^{(q+1)/2} $, which satisfies that $ \gamma \in \F_{q^2} \setminus \F_q $, $ \delta = \gamma^2 \in \F_q^* $ and
\begin{equation}
\gamma^q = - \gamma.
\label{eq_gamma_q_odd_GRS}
\end{equation}
If $ q $ is even, since $ {\rm gcd}(m,q-1) = {\rm gcd}(2,q-1) = 1 $, for any distinct $ x_1,x_2, \ldots, x_n \in \F_q $, we have that $ x_1^2,x_2^2, \ldots, x_n^2 \in \F_q $ are also distinct. If $ q $ is odd, since $ 2n $ divides $ q-1 $, there exists a multiplicative subgroup $ \{ a_1, a_2, \ldots, a_n \} \subseteq \F_q^* $ of size $ n $ formed by squares. That is, there exist $ x_1,x_2, \ldots, x_n \in \F_q^* $ such that $ a_i = x_i^2 $, for $ i \in [n] $, and $ a_1,a_2, \ldots, a_n $ are distinct.

The evaluation points and multipliers in Corollary \ref{cor_GRS_powers} are, respectively,
$$ a_i = x_i^2 \in \F_q \qquad \textrm{and} \qquad \beta_i^\prime = 1 + \gamma x_i \in \F_{q^2}^*, $$
for $ i \in [n] $. However, we will need to modify the multipliers. 

If $ q $ is even, since $ {\rm gcd}(2,q-1) = 1 $, squaring is bijective in $ \F_q^* $ and there exist unique $ v_1,v_2, \ldots, v_n \in \F_q^* $ such that 
$$ v_i^2 = \frac{L_i}{N_{q,2}(\beta_i^\prime)} \in \F_q^* , \qquad \textrm{where} \qquad L_i = \prod_{j \in [n] \setminus \{i\}} (a_i-a_j)^{-1} \in \F_q^*, $$
and where $ N_{q,2} : \F_{q^2}^* \longrightarrow \F_q^* $ denotes the norm of the extension $ \F_q \subseteq \F_{q^2} $ (i.e., $ N_{q,2}(\beta) = \beta^{q+1} $, for all $ \beta \in \F_{q^2}^* $). We define then the multipliers for $ q $ even as
$$ \beta_i = v_i \beta_i^\prime = v_i + \gamma (v_ix_i) \in \F_{q^2}^* , $$
for $ i \in [n] $. If $ q $ is odd, since $ x_i \in \F_q^* $, we define
$$ \beta_i = x_i \beta_i^\prime = x_i + \gamma x_i^2 \in \F_{q^2}^*, $$
for $ i \in [n] $. Our target codes will be $ \C = \C_{RS,h}(\aaa,\bbeta) \subseteq \F_{q^2}^n $ as in (\ref{eq_def_GRS_code}) and its Hermitian dual $ \SSS = \C^{\perp_H} \subseteq \F_{q^2}^n $, where such a dual is taken with respect to the Hermitian inner product
\begin{equation}
\langle \xx, \yy \rangle_H = \sum_{i=1}^n x_i y_i^q,
\label{eq_hermitian_product}
\end{equation}
for $ \xx,\yy \in \F_{q^2}^n $. It is easy to see that
$$ \langle \xx,\yy \rangle_H - \langle \xx,\yy \rangle_H^q = (\gamma^q - \gamma) \langle \xx,\yy \rangle_s, $$ 
for $ \xx,\yy \in \F_{q^2}^n $. Thus $ \C^{\perp_H} \subseteq \C^{\perp_s} $ and, by counting dimensions over $ \F_q $, we have that $ \C^{\perp_H} = \C^{\perp_s} $.

\begin{theorem} [\textbf{Power evaluation points}] \label{th_quantum_GRS_codes}
With notation and assumptions as above, assume that $ 2h < n $ and $ h \geq 1 $, and define $ \C = \C_{RS,h}(\aaa,\bbeta) \subseteq \F_{q^2}^n $. Then $ \SSS = \C^{\perp_H} \subseteq \C $, $ \C $ is M$2$D and the stabilizer quantum code $ \Q $ built from $ \C $ and $ \SSS $ is an optimal asymmetric quantum MDS code with parameters
$$ [[n,n-2h,h+1]]_q \qquad \textrm{and} \qquad \dd_\lambda(\Q) = \min \{ \lambda h +1, 2h + 1 \}, \qquad \forall \lambda \geq 1. $$
\end{theorem}
\begin{proof}
First, $ \C_{RS,h}(\aaa,\bbeta^\prime) $ is M$2$D by Corollary \ref{cor_GRS_powers}. Since $ \C_{RS,h}(\aaa,\bbeta) $ is the same code but multiplying the $ i $th entry of every codeword by $ v_i^{-1} \in \F_q^* $ for $ q $ even, and by $ x_i^{-1} \in \F_q^* $ for $ q $ odd, for $ i \in [n] $, then $ \C_{RS,h}(\aaa,\bbeta) $ is also M$2$D. 

Assume that $ q $ is even. By the Lagrange interpolation formula, we have that
$$ X^t = \sum_{i=1}^n a_i^t L_i \prod_{j \in [n] \setminus \{i\}} (X-a_j) \in \F_q[X], $$
for $ t \in [0,n-1] $. Therefore, by looking at the coefficient of $ X^{n-1} $ on both sides, we have
\begin{equation}
\sum_{i=1}^n a_i^t L_i = 0,
\label{eq_Xt_lagrange}
\end{equation}
for all $ t \in [0,n-2] $. Next for $ s,t \in [0,h-1] $, since $ s+t \leq 2h-2 \leq n-2 $, we have that
$$ \sum_{i=1}^n \beta_i \beta_i^q a_i^{s+t} = \sum_{i=1}^n v_i^2 N_{q,2}(\beta_i^\prime) a_i^{s+t} = \sum_{i=1}^n L_i a_i^{s+t} = 0. $$
We deduce that $ H_h^q H_h^\intercal = 0 $, where $ H_h^q \in \F_{q^2}^{h \times n} $ is obtained from $ H_h \in \F_{q^2}^{h \times n} $ by raising every entry to the $ q $th power. We have that $ H_h^q $ is a generator matrix of $ \C^{\perp_H} \subseteq \F_{q^2}^n $. To see this, notice that $ \cc \in \C^{\perp_H} $ if and only if $ \cc^q \in \C^\perp $ (the Euclidean dual). Since $ H_h $ generates $ \C^\perp $, then $ H_h^q $ generates $ \C^{\perp_H} $ (as $ \F_{q^2} $-linear codes in both cases). Now from $ H_h^q H_h^\intercal = 0 $ we conclude that $ \SSS = \C^{\perp_H} \subseteq \C $. 

Now assume that $ q $ is odd. Let $ \zeta \in \F_q^* $ be a generator of the multiplicative subgroup $ \{ a_1,a_2, \ldots, a_n \} $ $ \subseteq \F_q^* $. Then
$$ \sum_{i=1}^n a_i^u = \sum_{j=0}^{n-1} \zeta^{ju} = \frac{\zeta^{nu} - 1}{\zeta^u - 1} = 0, $$
for $ u \in [n-1] $. Moreover, since $ \gamma^q = - \gamma $ and $ \gamma^2 = \delta $ in this case, then
$$ N_{q,2}(\beta_i) = x_i^2(1 + \gamma x_i)(1 - \gamma x_i) = x_i^2(1 - \gamma^2x_i^2) = a_i - \delta a_i^2, $$
for $ i \in [n] $. Hence for $ s,t \in [0,h-1] $, since $ s+t+2 \leq 2h \leq n-1 $, we have that
$$ \sum_{i=1}^n \beta_i \beta_i^q a_i^{s+t} = \sum_{i=1}^n (a_i - \delta a_i^2) a_i^{s+t} = \sum_{i=1}^n a_i^{s+t+1} - \delta \sum_{i=1}^n a_i^{s+t+2} = 0. $$
Thus as before, we also have that $ \SSS = \C^{\perp_H} \subseteq \C $ in this case.

Finally, in both cases ($ q $ even or odd), since $ \dim_{\F_q}(\SSS) = 2h $ and $ \dd_2(\C) = 2h+1 $, the optimality of $ \Q $ follows from Corollary \ref{cor_M2D_optimality_quantum}.
\end{proof}

\subsection{Constructions from multiplicity codes} \label{subsec_quantum_multiplicity}

Finally, we will construct optimal asymmetric quantum codes and MDS codes from multiplicity codes as in Section \ref{sec_multiplicity}. We also fix $ m=2 $ in this subsection.

Fix $ n \leq q+1 $, $ r \in [n-1] $, and distinct $ a_1,a_2, \ldots, a_n \in \F_q \cup \{ \infty \} $. For $ f(X) = f_0 + f_1X + \cdots + f_{r-1}X^{r-1} \in \F_q[X]_{< r} $, we define $ u_i(f),v_i(f) \in \F_q $ by
$$ (u_i(f),v_i(f)) = J^{(2)}_{a_i}(f) = \left\lbrace \begin{array}{ll}
(f^\prime(a_i), f(a_i)) & \textrm{ if } a_i \neq \infty , \\
(f_{r-2},f_{r-1}) & \textrm{ if } a_i = \infty,
\end{array} \right. $$
for $ i \in [n] $, where $ f_j = 0 $ if $ j < 0 $. We will modify the multiplicity code from (\ref{eq_def_multiplicity}) and consider instead
$$ \C_{M,2,r}(\aaa,\ww) = \{ (w_i u_i(f), v_i(f))_{i=1}^n : f \in \F_q[X]_{< r} \} \subseteq (\F_q^2)^n, $$
where $ \ww = (w_1,w_2, \ldots, w_n) \in (\F_q^*)^n $, which will be defined later. We have that $ \C_{M,2,r}(\aaa,\ww) $ is ordered MDS, since so is $ \C_{M,2,r}(\aaa) $ by Theorem \ref{th_multiplicity_MmD} and $ w_i \in \F_q^* $, for $ i \in [n] $. Fix $ \gamma \in \F_{q^2} \setminus \F_q $. Thus the $ \F_q $-linear code
\begin{equation}
\SSS = \{ (w_i u_i(f) + \gamma v_i(f))_{i=1}^n : f \in \F_q[X]_{< r} \} \subseteq \F_{q^2}^n
\label{eq_def_S_multiplicity}
\end{equation}
satisfies by Theorem \ref{th_multiplicity_MmD} that
\begin{equation}
\dim_{\F_q}(\SSS) = r \qquad \textrm{and} \qquad \dd_2(\SSS) = 2n - r + 1,
\label{eq_S_multiplicity_parameters}
\end{equation}
and is M$2$D if $ r $ is even. The challenge will be to choose $ \ww \in (\F_q^*)^n $ adequately so that $ \SSS \subseteq \SSS^{\perp_s} $. By the definition of the symplectic form (\ref{eq_simplectic}), $ \SSS \subseteq \SSS^{\perp_s} $ if and only if
\begin{equation}
\sum_{i=1}^n w_i (u_i(f)v_i(g) - v_i(f)u_i(g)) = 0, 
\label{eq_multiplicity_symplectic_duality}
\end{equation}
for all $ f(X),g(X) \in \F_q[X]_{< r} $. By bilinearity, (\ref{eq_multiplicity_symplectic_duality}) holds for all $ f(X),g(X) \in \F_q[X]_{< r} $ if and only if it holds for $ f(X) = X^s $ and $ g(X) = X^t $, for all $ s,t \in [0, r-1] $. 

\begin{theorem} [\textbf{Affine multiplicity codes}] \label{th_quantum_multiplicity_affine}
With notation and assumptions as above, assume that $ 2 \leq n \leq q $, $ r \leq n-1 $ if $ q $ is even, and $ 2r \leq n + 2 $ if $ q $ is odd. Assume also that $ a_1,a_2, \ldots, a_n \in \F_q $ (none are infinite), and define 
$$ w_i = \left\lbrace \begin{array}{ll}
L_i^2 & \textrm{ if } q \textrm{ is even}, \\
L_i & \textrm{ if } q \textrm{ is odd},
\end{array} \right. $$
where $ L_i = \prod_{j \in [n] \setminus \{ i \}} (a_i-a_j)^{-1} \in \F_q^* $, for $ i \in [n] $. If $ \SSS \subseteq \F_{q^2}^n $ is as in (\ref{eq_def_S_multiplicity}), then $ \SSS \subseteq \SSS^{\perp_s} = \C $ and the stabilizer quantum code $ \Q $ built from $ \C $ and $ \SSS $ is an optimal asymmetric quantum code. If furthermore $ r = 2h $, with $ h \in \N $, then $ \Q $ is an optimal asymmetric quantum MDS code with parameters
$$ [[n,n-2h,h+1]]_q \qquad \textrm{and} \qquad \dd_\lambda(\Q) = \min \{ \lambda h +1, 2h + 1 \}, \qquad \forall \lambda \geq 1. $$
\end{theorem}
\begin{proof}
Given $ f(X) = X^s $ and $ g(X) = X^t $, for $ s,t \in \N $ with $ t < s $, we have that
$$ f^\prime(X) g(X) - f(X) g^\prime(X) = (s-t)X^{s+t-1}. $$
Thus, since $ a_1,a_2, \ldots, a_n \in \F_q $ (they are finite), then (\ref{eq_multiplicity_symplectic_duality}) holds for $ f(X) = X^s $ and $ g(X) = X^t $, for all $ s,t \in [0,r-1] $, if and only if 
\begin{equation}
(s-t) \sum_{i=1}^n w_i a_i^{s+t-1} = 0 ,
\label{eq_multiplicity_symplectic_duality_affine}
\end{equation}
for all $ s,t \in [0,r-1] $ with $ t < s $ (for $ s=t $, the conditions are trivially satisfied). 

Assume first that $ q $ is odd and $ 2r \leq n+2 $. Let $ s,t \in [0,r-1] $ with $ t < s $. Thus $ s \leq r-1 $ and $ t \leq r-2 $, and consequently $ s+t-1 \leq 2r-4 \leq n-2 $. Hence in the same way as in (\ref{eq_Xt_lagrange}), we have that
$$ \sum_{i=1}^n w_i a_i^{s+t-1} = \sum_{i=1}^n L_ia_i^{s+t-1} = 0 . $$
Thus $ \SSS \subseteq \SSS^{\perp_s} $ in this case. 

Assume next that $ q $ is even and $ r \leq n-1 $. In this case, if $ s-t $ is even, then clearly (\ref{eq_multiplicity_symplectic_duality_affine}) holds since $ \F_q $ has characteristic $ 2 $. If $ s-t $ is odd, then $ s+t $ is odd, so $ s+t-1 $ is even. Hence $ s+t-1 = 2j $, for some $ j \in \N $. As before, since $ s \neq t $, then $ 2 j = s+t-1 \leq 2r-4 $, that is, $ j \leq r-2 \leq n-2 $. Therefore, again as in (\ref{eq_Xt_lagrange}), we have that
$$ \sum_{i=1}^n w_i a_i^{s+t-1} = \sum_{i=1}^n L_i^2 a_i^{2j} = \left( \sum_{i=1}^n L_i a_i^j \right)^2 = 0, $$
again using that $ \F_q $ has characteristic $ 2 $. Thus $ \SSS \subseteq \SSS^{\perp_s} $ also in this case.

Therefore, we may construct $ \Q $ from $ \SSS $ and $ \C = \SSS^{\perp_s} $. Since $ \dim_{\F_q}(\SSS) = r $ and $ \dd_2(\SSS) = 2n - r + 1 $ (see (\ref{eq_S_multiplicity_parameters})), the result follows from Corollary \ref{cor_M2D_optimality_quantum}.
\end{proof}

We conclude with a construction of length $ n = q+1 $ by using also the point at infinity.

\begin{theorem} [\textbf{Projective multiplicity codes}] \label{th_quantum_multiplicity_projective}
With notation and assumptions as above, let $ n = q+1 $ and $ \{ a_1,a_2, \ldots, a_n \} = \F_q \cup \{ \infty \} $. Assume also that $ r \leq q-2 $ if $ q $ is even, and $ 2r \leq q+3 $ if $ q $ is odd. Then there exists $ \ww \in (\F_q^*)^{q+1} $ such that, if $ \SSS \subseteq \F_{q^2}^n $ is as in (\ref{eq_def_S_multiplicity}), then $ \SSS \subseteq \SSS^{\perp_s} = \C $ and the stabilizer quantum code $ \Q $ built from $ \C $ and $ \SSS $ is an optimal asymmetric quantum code. If furthermore $ r = 2h $, with $ h \in \N $, then $ \Q $ is an optimal asymmetric quantum MDS code with parameters
$$ [[n,n-2h,h+1]]_q \qquad \textrm{and} \qquad \dd_\lambda(\Q) = \min \{ \lambda h +1, 2h + 1 \}, \qquad \forall \lambda \geq 1. $$
\end{theorem}
\begin{proof}
We may assume $ \{ a_1,a_2, \ldots, a_q \} = \F_q $ and $ a_{q+1} = \infty $. In all cases, we will choose $ w_{q+1} = 1 $. We can also define $ L_i = \prod_{j \in [q] \setminus \{ i \}} (a_i-a_j)^{-1} \in \F_q^* $, for $ i \in [q] $. In fact, taking derivatives in $ X^q-X = \prod_{j=1}^q (X-a_j) $ and evaluating in $ a_i $, we obtain that $ L_i = -1 $, for all $ i \in [q] $.

In this case, (\ref{eq_multiplicity_symplectic_duality}) holds for $ f(X) = X^s $ and $ g(X) = X^t $, for $ s,t \in [0,r-1] $, if and only if
\begin{equation}
(s-t) \sum_{i=1}^q w_i a_i^{s+t-1} = \Delta_{\infty}(s,t),
\label{eq_multiplicity_symplectic_duality_projective}
\end{equation}
for all $ s,t \in [0,r-1] $ with $ t < s $ (for $ s=t $, the conditions are trivially satisfied), where 
$$ \Delta_{\infty}(s,t) = u_{q+1}(X^t) v_{q+1}(X^s) - v_{q+1}(X^t)u_{q+1}(X^s) = \left\lbrace \begin{array}{ll}
1 & \textrm{ if } s = r-1, t = r-2, \\
-1 & \textrm{ if } s = r-2, t = r-1, \\
0 & \textrm{ otherwise}.
\end{array} \right. $$
By setting $ u = s+t-1 $, we see that (\ref{eq_multiplicity_symplectic_duality_projective}) holds for all $ s,t \in [0,r-1] $, with $ t < s $, if
\begin{equation}
\sum_{i=1}^q w_i a_i^u = \left\lbrace \begin{array}{ll}
0 & \textrm{ if } 0 \leq u \leq 2r - 5 , \\
1 & \textrm{ if } u = 2r-4,
\end{array} \right.
\label{eq_multiplicity_symplectic_duality_projective_final}
\end{equation}
for all $ u \in [0,2r-4] $, in the case $ r \geq 2 $. The case $ r=1 $ is particularly simple and is omitted from the proof, i.e., we assume $ r \geq 2 $ from now on.

Assume first that $ q $ is odd, and set $ d = q + 3 - 2r \geq 0 $. Let $ g(X) \in \F_q[X] $ be a monic irreducible polynomial of degree $ d $ if $ d \geq 2 $ (which exists by \cite[Cor. 2.11]{lidl}), and let $ g(X) = 1 $ if $ d = 0 $ (notice that $ d $ is even). In this case, we define
$$ w_i = g(a_i) L_i = - g(a_i) \in \F_q^*, $$
for $ i \in [q] $. For $ u \in [0,2r-4] $, we have that
$$ \deg(X^ug(X)) \leq (2r-4) + (q+3-2r) = q-1. $$
Now, by the Lagrange interpolation formula, we have that
$$ X^u g(X) = \sum_{i=1}^q a_i^u g(a_i) L_i \prod_{j \in [q] \setminus \{ i \}} (X - a_j) \in \F_q[X]. $$
Hence, looking at the coefficient at degree $ q-1 $ on both sides, we deduce that
$$ \sum_{i=1}^q w_i a_i^u = \sum_{i=1}^q a_i^u g(a_i) L_i = \left\lbrace \begin{array}{ll}
0 & \textrm{ if } 0 \leq u \leq 2r - 5 , \\
1 & \textrm{ if } u = 2r-4,
\end{array} \right. $$
and (\ref{eq_multiplicity_symplectic_duality_projective_final}) holds. Thus $ \SSS \subseteq \SSS^{\perp_s} $.

Assume now that $ q $ is even, and set $ d = q - r + 1 \geq 2 $. Again, let $ g(X) \in \F_q[X] $ be a monic irreducible polynomial of degree $ d $. In this case, we define
$$ w_i = (g(a_i)L_i)^2 = g(a_i)^2 \in \F_q^*, $$
for $ i \in [q] $. Let $ s,t \in [0,r-1] $ with $ t < s $. If $ s-t $ is even, then clearly (\ref{eq_multiplicity_symplectic_duality_projective}) holds since $ \F_q $ has characteristic $ 2 $. Assume then that $ s-t $ is odd, hence $ s+t-1 $ is even, thus there exists $ j \in [0,r-2] $ such that $ s+t-1 = 2j $. In this case, we have that
$$ \deg(X^jg(X)) \leq (r-2) + (q-r+1) = q-1. $$
Once again, looking at the coefficient at degree $ q-1 $ in the Lagrange interpolation formula, we obtain
$$ \sum_{i=1}^q w_i a_i^{s+t-1} = \sum_{i=1}^q a_i^{2j} g(a_i)^2 L_i^2 = \left( \sum_{i=1}^q a_i^j g(a_i) L_i \right)^2 = \left\lbrace \begin{array}{ll}
0 & \textrm{ if } 0 \leq j \leq r-3 , \\
1 & \textrm{ if } j = r-2,
\end{array} \right. $$
and (\ref{eq_multiplicity_symplectic_duality_projective}) holds. Thus $ \SSS \subseteq \SSS^{\perp_s} $ also in this case.

Again, we may construct $ \Q $ from $ \SSS $ and $ \C = \SSS^{\perp_s} $. Since $ \dim_{\F_q}(\SSS) = r $ and $ \dd_2(\SSS) = 2n - r + 1 $ (see (\ref{eq_S_multiplicity_parameters})), the result follows from Corollary \ref{cor_M2D_optimality_quantum}.
\end{proof}

\section{Summary of parameters} \label{sec_summary_param}

In this section, we summarize the parameters of the M$\lambda$D (classical) codes and optimal asymmetric quantum MDS codes obtained in this work. 

For a (linear or nonlinear) M$\lambda$D code $ \C \subseteq \F_{q^m}^n $, we define $ k = \log_{q^m}|\C| $, i.e., $ |\C| = q^{mk} $, where $ k $ is a positive integer. The corresponding minimum distance is $ \dd_\lambda(\C) = \lambda (n-k) + 1 $. In all cases, $ 1 \leq k \leq n-1 $, $ m \geq 2 $, $ \lambda \geq 1 $ (a real number) and $ h = n-k $. We also define (as real intervals, not integer intervals)
$$ \Lambda_m(k) = \left\lbrace \begin{array}{ll}
[1,\infty) & \textrm{ if } k < m, \\
{}[1,m] & \textrm{ if } k \geq m,
\end{array} \right. 
\qquad \textrm{and} \qquad
T_s(u) = 1 + s \left\lceil\frac{q-1}{q}u\right\rceil,
$$
for $ u \in \N $. Recall that by Proposition \ref{prop_MmD_optimality}, if there exists a (linear or nonlinear) M$\lambda$D code $ \C \subseteq \F_{q^m}^n $ with $ |\C| = q^{mk} $, then $ \lambda \in \Lambda_m(k) $. Moreover, every (linear or nonlinear) M$m$D code is M$\lambda$D simultaneously for all $ \lambda \in \Lambda_m(k) $.

Table \ref{tab_classical_parameters} provides the parameters of the explicit M$\lambda$D codes obtained in this work. The rows corresponding to Corollary \ref{cor_kplus1_wise_indep} require an auxiliary Hamming-metric code with parameters $ [n,n-r,\delta]_q $, where $ 1 \leq r \leq \min\{m,n\} $, and $ \delta = \infty $ if $ r = n $.

\begin{table}[!htbp]
\centering
\footnotesize
\setlength{\tabcolsep}{3pt}
\renewcommand{\arraystretch}{1.4}
\caption{Summary of parameters of the explicit M$\lambda$D codes in this work. }
\label{tab_classical_parameters}
\begin{tabularx}{\textwidth}{
@{}
>{\raggedright\arraybackslash}p{.20\textwidth}
>{\centering\arraybackslash}p{.13\textwidth}
>{\raggedright\arraybackslash}p{.23\textwidth}
>{\raggedright\arraybackslash}X
>{\raggedright\arraybackslash}p{.19\textwidth}
@{}
}
\toprule
\textbf{Construction}
& \textbf{Field of linearity}
& \textbf{Length $n$}
& \textbf{Restrictions}
& \textbf{M$\lambda$D weights $\lambda$}\\
\midrule

\multicolumn{5}{@{}l}{\textit{Generalized Reed--Solomon codes}}\\[2pt]

Corollary \ref{cor_GRS_simple}
& $\F_{q^m}$
& $n\leq q$
& $k<m$
& $\lambda\geq1$\\

Corollary \ref{cor_GRS_simple}
& $\F_{q^m}$
& $n\leq q$
& $k\geq m$
& $\displaystyle 1\leq\lambda\leq
1+\frac{m-1}{h}$\\[3pt]

Corollary \ref{cor_GRS_powers}
& $\F_{q^m}$
& $\displaystyle n\leq
1+\frac{q-1}{\gcd(m,q-1)}$
& none
& $\lambda\in\Lambda_m(k)$\\

\midrule
\multicolumn{5}{@{}l}{\textit{Multiplicity codes}}\\[2pt]

Theorem \ref{th_multiplicity_MmD}
& $\F_q$
& $n\leq q+1$
& none
& $\lambda\in\Lambda_m(k)$\\

\midrule
\multicolumn{5}{@{}l}{
\textit{Relaxed Gabidulin codes}}\\[2pt]

Corollary \ref{cor_kplus1_wise_indep}
& $\F_{q^m}$
& auxiliary code
& $k\leq\delta-2$
& $\lambda\geq1$\\

Corollary \ref{cor_kplus1_wise_indep}
& $\F_{q^m}$
& auxiliary code
& $\delta\geq\lambda h+1$
& $\displaystyle
1\leq\lambda\leq\frac{\delta-1}{h}$\\[3pt]

Corollary \ref{cor_gabidulin_BCH}
& $\F_{q^m}$
& $q^s-1$, $s\geq1$
& $m\geq T_s(k)$
& $\lambda\geq1$\\

Corollary \ref{cor_gabidulin_BCH}
& $\F_{q^m}$
& $q^s-1$, $s\geq1$
& $\lambda h\leq n$,\newline
  $m\geq T_s(\lceil\lambda h\rceil-1)$
& $\lambda\geq1$ satisfying the restrictions\\

\bottomrule
\end{tabularx}
\end{table}

Notice that, as shown in Table \ref{tab_classical_parameters}, multiplicity codes cover a larger range of parameters than GRS codes. However, in the quantum constructions shown below, each will yield parameter ranges that complement each other (due to the duality constraints). Furthermore, GRS codes are $ \F_{q^m} $-linear, whereas multiplicity codes are only guaranteed to be $ \F_q $-linear. Finally, the relaxed Gabidulin code constructions only cover dimensions $ k < m $ or $ k > n-m $, but achieve much larger lengths $ n $ with respect to $ q $ than GRS and multiplicity codes.

We now turn to optimal asymmetric quantum MDS codes. In this case, the quantum code $ \Q \subseteq \mathbb{C}^{q^n} $ is obtained from $ \F_q $-linear $ \SSS \subseteq \C = \SSS^{\perp_s} \subseteq \F_{q^2}^n $ (or $ \F_{q^2} $-linear codes with Hermitian duality). Since we only collect quantum MDS codes, we only cover the constructions with even redundancy $ \dim_{\F_q}(\SSS) = r = 2h $, for $ h \in \N $ with $ h \geq 1 $ and $ 2h \leq n-1 $. In all cases, $ \Q $ has optimal $ \dd_\lambda(\Q) = \min\{ \lambda h+1, 2h+1 \} $ simultaneously for all reals $ \lambda \geq 1 $. In particular, their ordinary Hamming distance is $ \dd_H(\Q) = h+1 $.

Table \ref{tab_quantum_parameters} provides the parameters of the explicit optimal asymmetric quantum MDS codes obtained in this work.

\begin{table}[!htbp]
\centering
\small
\setlength{\tabcolsep}{4pt}
\renewcommand{\arraystretch}{1.4}
\caption{Summary of parameters of the explicit optimal asymmetric quantum MDS codes in this work.}
\label{tab_quantum_parameters}
\begin{tabularx}{\textwidth}{
@{}
>{\raggedright\arraybackslash}p{.24\textwidth}
>{\centering\arraybackslash}p{.14\textwidth}
l
>{\raggedright\arraybackslash}p{.20\textwidth}
>{\raggedright\arraybackslash}X
@{}
}
\toprule
\textbf{Construction}
& \textbf{Field of linearity}
& \textbf{Field size}
& \textbf{Length $n$}
& \textbf{Restrictions}\\
\midrule

\multicolumn{5}{@{}l}{\textit{Generalized Reed--Solomon codes}}\\[2pt]

Theorem \ref{th_quantum_GRS_codes}
& $\F_{q^2}$
& $q$ even
& $3\leq n\leq q$
& none\\[3pt]

Theorem \ref{th_quantum_GRS_codes}
& $\F_{q^2}$
& $q$ odd
& $\displaystyle n\mid\frac{q-1}{2}$
& none\\

\midrule

\multicolumn{5}{@{}l}{\textit{Multiplicity codes}}\\[2pt]

Theorem \ref{th_quantum_multiplicity_affine}
& $\F_q$
& $q$ even
& $3\leq n\leq q$
& none\\[3pt]

Theorem \ref{th_quantum_multiplicity_affine}
& $\F_q$
& $q$ odd
& $3\leq n\leq q$
& $4h\leq n+2$\\[3pt]

Theorem \ref{th_quantum_multiplicity_projective}
& $\F_q$
& $q$ even
& $n=q+1$
& $2h\leq q-1$\\[3pt]

Theorem \ref{th_quantum_multiplicity_projective}
& $\F_q$
& $q$ odd
& $n=q+1$
& $4h\leq q+3$\\

\bottomrule
\end{tabularx}
\end{table}

\section*{Disclosure on AI usage}

OpenAI's ChatGPT-6.2 was used to find related literature, for improving the Latex code and to find spelling, notational and mathematical errors in the manuscript. It also helped explore new constructions of maximum subfield distance codes and the corresponding quantum codes. The author takes responsibility for the correctness of the results.

\section*{Acknowledgements}

This work has been partially supported by Grant PID2022-138906NB-C21 funded by MICIU/AEI/ 10.13039/501100011033 and by ERDF/EU, and Grant CLU-2025-1-02-IMUVA by the Department of Education of the Junta de Castilla y León and FEDER Funds.

{\small

\bibliographystyle{plain}

}



\section*{Appendix: asymmetric noise and partial erasures} \label{appendix_channels}
\addcontentsline{toc}{section}{Appendix: asymmetric noise and partial erasures}

In this Appendix, we provide two correction scenarios in which the subfield metric is particularly natural: channels with asymmetric noise and those with partial erasures. The first scenario extends the asymmetric quantum noise case explained in Section \ref{subsec_quantum_background}, where phase-shift errors are more likely than flip errors. The channel with asymmetric noise in the quantum scenario was already treated in \cite[Sec. 4.1]{galindo}.

\subsection*{Channels with asymmetric noise} \label{subsec_app_asymmetric_noise}
\addcontentsline{toc}{subsection}{Channels with asymmetric noise}

Consider $ n $ shots or realizations of a memoryless additive channel over $ \F_{q^m} $, with input $ \xx \in \F_{q^m}^n $ and output $ \yy = \xx + \ee \in \F_{q^m}^n $, where $ \ee \in \F_{q^m}^n $ is the error vector. We assume the components $ e_1,e_2, \ldots, e_n \in \F_{q^m} $ are independent and identically distributed, according to the probability distribution
\begin{equation}
P(e_i = z) = \left\lbrace \begin{array}{ll}
p_0 & \textrm{ if } z = 0, \\
p_1 = \frac{p_1^\prime}{q-1} & \textrm{ if } z \in \F_q^*, \\
p_2 = \frac{p_2^\prime}{q^m-q} & \textrm{ if } z \in \F_{q^m} \setminus \F_q,
\end{array} \right.
\label{eq_probability_asymmetric_noise}
\end{equation}
for $ z \in \F_{q^m} $, for real numbers $ p_0,p_1^\prime,p_2^\prime \in (0,1) $ such that $ p_0 + p_1^\prime + p_2^\prime = 1 $. We will assume that $ p_0 > p_1 \geq p_2 > 0 $ and define (using natural logarithms)
\begin{equation}
\alpha = \log\left( \frac{p_0}{p_1} \right) > 0, \qquad \textrm{and} \qquad \lambda = \frac{\log \left( \frac{p_0}{p_2} \right)}{\log \left( \frac{p_0}{p_1} \right)} = 1 + \frac{\log \left( \frac{(q^m-q)p_1^\prime}{(q-1)p_2^\prime} \right)}{\log \left( \frac{(q-1)p_0}{p_1^\prime} \right)} \geq 1.
\label{eq_def_probabilities_lambda}
\end{equation}
The probability of an error $ \ee \in \F_{q^m}^n $ with $ a $ coordinates in $ \F_q^* $ and $ b $ coordinates in $ \F_{q^m} \setminus \F_q $ is therefore
\begin{equation}
P(\ee) = p_0^{n-a-b}p_1^a p_2^b = p_0^n e^{-\alpha (a+\lambda b)} = p_0^n e^{-\alpha \wt_\lambda(\ee)}.
\label{eq_probability_error_e}
\end{equation}
As a consequence, for a classical (linear or nonlinear) code $ \C \subseteq \F_{q^m}^n $, maximizing the conditional probability of receiving $ \yy \in \F_{q^m}^n $ having sent $ \cc \in \C $ is equivalent to minimizing $ \dd_\lambda(\yy,\cc) $. In other words, in this channel, maximum likelihood decoding is equivalent to minimum $ \lambda $-distance decoding. This result was obtained in \cite[Prop. 4.1]{galindo} in the case $ m=2 $ (setting $ p_1^\prime = p_Z $ and $ p_2^\prime = p_X $). This is the case of interest in asymmetric quantum error correction as described in Subsection \ref{subsec_quantum_background}. In that case, $ e_i \in \F_q^* $ means that a phase-shift error happened in position $ i $, and $ e_i \in \F_{q^2} \setminus \F_q $ means that a flip error (and possibly also a phase-shift error) occurred in position $ i $. 

In general, a physical interpretation of this channel is as follows. First, each error component $ e_i \in \F_{q^m} $ represents errors in $ m $ components over $ \F_q $. To see this, represent each symbol in $ \F_{q^m} $ as a vector in $ \F_q^m $ using a basis $ \gamma_1,\gamma_2, \ldots, \gamma_m \in \F_{q^m} $ of $ \F_{q^m} $ over $ \F_q $. Choose it satisfying also that $ \gamma_1 = 1 $. Then two mechanisms produce errors. First, a more likely mechanism produces an error in the first component in $ \F_q^m $, which corresponds to the subfield $ \F_q \subseteq \F_{q^m} $ (since $ \gamma_1 = 1 $), and a second less likely mechanism produces an error somewhere in the $ m $ components over $ \F_q $, i.e., an error potentially affecting the whole block $ \F_q^m \cong \F_{q^m} $.

\subsection*{Channels with partial erasures} \label{subsec_app_partial_erasures}
\addcontentsline{toc}{subsection}{Channels with partial erasures}

We now describe an erasure channel where erasures in one specific component are more likely than erasures in the other components. Let the input space be $ \F_{q^m}^n $. As above, fix a basis $ \gamma_1, \gamma_2, \ldots, \gamma_m \in \F_{q^m} $ of $ \F_{q^m} $ over $ \F_q $, with $ \gamma_1 = 1 $. An erasure pattern is a pair of disjoint subsets $ \A , \B \subseteq [n] $. Set $ a = |\A| $ and $ b = |\B| $. Then the channel for the erasure pair $ (\A,\B) $ is given by the $ \F_q $-linear projection map 
$$ \begin{array}{rcl}
\pi_{\A,\B} : \F_{q^m}^n & \longrightarrow & \F_{q^m}^{n-a-b} \times (\F_{q^m}/\F_q)^a \\
 \xx & \mapsto & ((x_i)_{i \in [n] \setminus (\A \cup \B)}, (x_i + \F_q)_{i \in \A}),
\end{array} $$
for $ \xx \in \F_{q^m}^n $. If we represent a symbol $ x_i \in \F_{q^m} $ as a vector in $ \F_q^m $ using the basis $ \gamma_1, \gamma_2, \ldots, \gamma_m $ (with $ \gamma_1 = 1 $), then the coset $ x_i + \F_q $ represents the same information as the last $ m-1 $ components of $ x_i $ seen as a vector in $ \F_q^m $. That is, only the first component of $ x_i $ is lost. The kernel of the projection $ \pi_{\A,\B} $ is the $ \F_q $-linear subspace
$$ \ker(\pi_{\A,\B}) = \V_{\A,\B} \subseteq \F_{q^m}^n, $$
as in Definition \ref{def_support_spaces}. Given an $ \F_q $-linear code $ \C \subseteq \F_{q^m}^n $, it can correct the erasure pattern given by the pair $ (\A,\B) $ as above if and only if $ \pi_{\A,\B} $ restricted to $ \C $ is injective. In other words, if and only if
$$ \C \cap \ker(\pi_{\A,\B}) = \C \cap \V_{\A,\B} = 0. $$
If $ \dim_{\F_q}(\C) = mk $, then a necessary condition for this to happen is $ a + mb \leq m(n-k) $, by the dimension formula (\ref{eq_V_A_B_dimension}) for $ \V_{\A,\B} $. Now, if $ \C $ is M$m$D and $ a+mb \leq m(n-k) $, then the erasure pattern is correctable. In other words, M$m$D codes can correct every information-theoretically correctable erasure pattern in this channel. In fact, it is not hard to prove that $ \C $ is M$m$D if and only if it can correct all erasure patterns such that $ a + mb \leq m(n-k) $. In this scenario, if erasures in the first component in $ \F_q^m $ are more likely, then M$m$D codes are superior to the Hamming-metric correction guarantee of MDS codes over the alphabet $ \F_q^m \cong \F_{q^m} $. In fact, the latter is only guaranteed to correct patterns with $ m(a+b) \leq m(n-k) $, while the former can correct any pattern with $ a + mb \leq m(n-k) $ (see Remark \ref{remark_more_phase_shift_errors} for $ m=2 $).

\end{document}